\documentclass[10pt,letterpaper]{article}

\usepackage[letterpaper,top=1in,bottom=1in,left=1in,right=1in]{geometry}
\usepackage[utf8]{inputenc} 
\usepackage{graphicx}
\usepackage{multirow}
\usepackage{amsmath,amssymb,amsfonts}
\usepackage{amsthm}
\usepackage{mathrsfs}
\usepackage[title]{appendix}
\usepackage{xcolor}
\usepackage{textcomp}
\usepackage{manyfoot}
\usepackage{booktabs}
\usepackage{tabularx}
\usepackage{algorithm}
\usepackage{algorithmicx}
\usepackage{algpseudocode}
\usepackage{listings}
\usepackage{float}
\usepackage[numbers,square]{natbib}
\usepackage{titlesec}
\usepackage{caption}
\DeclareCaptionLabelFormat{suppfig}{Supplementary Figure #2}
\usepackage[hidelinks]{hyperref}
\hypersetup{pdfauthor={Su Young Lim and Wei Qiu},pdfsubject={},pdfkeywords={}}

\titleformat{\section}{\normalfont\bfseries\fontsize{14.35}{17.2}\selectfont}{}{0pt}{}
\titleformat{\subsection}{\normalfont\bfseries\fontsize{12}{14.4}\selectfont}{}{0pt}{}
\titleformat{\subsubsection}{\normalfont\bfseries\fontsize{10}{12}\selectfont}{}{0pt}{}
\titlespacing*{\section}{0pt}{22pt}{17pt}
\titlespacing*{\subsection}{0pt}{19pt}{9pt}
\titlespacing*{\subsubsection}{0pt}{14pt}{7pt}

\setcitestyle{numbers,square,sort,comma}
\let\ACEoriginalcite\cite
\renewcommand{\cite}[1]{\unskip\ \ACEoriginalcite{#1}}
\DeclareRobustCommand{\captionpm}{%
  \mbox{\rlap{\raisebox{0.55ex}{\fontsize{5.5}{6}\selectfont+}}--}%
}

\begin{document}

\vspace*{0.06in}
\begin{center}
{\normalfont\linespread{1}\fontsize{17.22}{27.4}\selectfont

Circadian immune rhythms shape daily oscillations in human biological age
\par
}
\end{center}
\vspace{6pt}
\begin{center}
{\normalfont\linespread{1}\fontsize{12}{17.4}\selectfont
Su Young Lim$^{1,*}$ and Wei Qiu$^{2,3,*}$\par}
\end{center}
\vspace{24pt}
\begin{center}
{\normalfont\linespread{1}\fontsize{9}{15.75}\selectfont
$^{1}$Department of Biosciences, Rice University, Houston, TX, USA\par
$^{2}$Department of Electrical and Computer Engineering, Rice University, Houston, TX, USA\par
$^{3}$Department of Computer Science, Rice University, Houston, TX, USA\par
$^{*}$Correspondence: Su Young Lim, \href{mailto:sl256@rice.edu}{\texttt{sl256@rice.edu}}; Wei Qiu, \href{mailto:wq8@rice.edu}{\texttt{wq8@rice.edu}}\par}
\end{center}

\vspace{24pt}
\begin{center}
{\normalfont\bfseries\linespread{1}\fontsize{9}{11}\selectfont Abstract\par}
\end{center}
\vspace{1pt}
\begin{list}{}{\setlength{\leftmargin}{24.9pt}\setlength{\rightmargin}{24.9pt}\setlength{\topsep}{0pt}\setlength{\partopsep}{0pt}\setlength{\parsep}{0pt}\setlength{\itemsep}{0pt}}
\item[]\noindent\begingroup\linespread{1}\fontsize{9}{13.7}\selectfont
Blood-based aging clocks are increasingly used to evaluate longevity interventions.
Epigenetic age has been reported to vary across the day, but why it oscillates, whether transcriptomic clocks also cycle, and whether fixed-hour sampling prevents bias remain unclear.
Here, we scored 34 epigenetic and transcriptomic aging clocks across more than 2,000 serial blood DNA methylation and RNA samples from multiple human time-series cohorts.
Fifteen epigenetic clocks oscillated over 24 hours, with standard age-predicting and pace-of-aging models peaking during the day alongside neutrophils; none remained rhythmic in purified neutrophils or after cell-composition adjustment, showing that these oscillations reflect shifting leukocyte proportions rather than cell-intrinsic methylation cycling.
Transcriptomic clocks oscillated on a separate schedule, peaking in the afternoon and lowest at night as naive T cell-associated transcripts declined in peripheral blood.
Within a normal day, collection time alone shifted predicted age by several years.
By contrast, sleep and bed-rest interventions left 24-hour mean age unchanged, instead altering circadian phase and shifting the transcriptomic age wave by 2 to 4 hours, meaning even a single blood draw at a fixed clock hour can register an apparent age change when internal phase moves.
Blood aging clocks thus capture daily immune cell trafficking alongside chronological aging, making time-of-day matching and circadian phase control essential in longitudinal studies.
\par\endgroup
\end{list}
\vspace{11pt}
\begin{list}{}{\setlength{\leftmargin}{24.9pt}\setlength{\rightmargin}{24.9pt}\setlength{\topsep}{0pt}\setlength{\partopsep}{0pt}}
\item[]\noindent{\linespread{1}\fontsize{9}{12}\selectfont\textbf{Keywords:} aging clock, biological age, epigenetic clock, transcriptomic clock, DNA methylation, neutrophil, naive T cell, sleep
\par}
\end{list}
\vspace{16pt}

\section{Introduction}\label{sec1}

Blood-based epigenetic and transcriptomic aging clocks are widely used to estimate human biological age and evaluate longevity interventions\cite{sehgal2026,lohman2023}.
These models, ranging from chronological, morbidity, and pace-of-aging DNA methylation clocks to peripheral blood RNA clocks, reduce genome-wide methylation or expression profiles to a single score of biological age or aging rate\cite{hannum2013,peters2015}.
Clinical and longitudinal studies typically compare pre- and post-intervention blood draws to look for modest effects, often fractions of a year per year in nutritional trials and 1 to 3 years in behavioral or exercise interventions\cite{sehgal2026,lohman2023,li2026cosmos}.
Such comparisons assume that an individual's predicted blood age is stable across 24 hours, so that a single blood draw reflects cumulative aging without interference from time of day.

Peripheral blood, however, changes in cellular makeup and gene expression over 24 hours.
Under circadian control, circulating leukocytes traffic continuously between blood and tissues, with neutrophils peaking during the day and B and T lymphocytes peaking at night\cite{ackermann2012,dimitrov2009}, while thousands of blood transcripts vary across the sleep--wake cycle\cite{arnardottir2014}.
Several immune features weighted heavily by blood aging clocks, including higher myeloid proportions and smaller naive T cell pools\cite{jonkman2026,fraser2024}, involve these same diurnally trafficking populations.
Standard methylation and RNA assays profile unsorted leukocytes, so day--night shifts in cell proportions alone could move predicted age within a single day.

Daily fluctuations have previously been reported for selected DNA methylation clocks\cite{koncevicius2024}, yet why these oscillations occur and whether they extend to blood transcriptomic clocks has remained unclear.
If predicted age cycles over 24 hours, unmatched blood draw times could introduce multi-year differences that might be misattributed to an intervention.
When circadian phase is not accounted for, interventions that alter sleep timing or light exposure could shift the circadian rhythm and alter predicted age from a single blood draw, even when blood is collected at a fixed clock hour and 24-hour mean age is unchanged.

Here, we examined within-person 24-hour dynamics across 31 epigenetic and three transcriptomic aging clocks in more than 2,000 serial blood DNA methylation and RNA samples from seven cohorts, supplemented by isolated-cell, paired sleep-deprivation, and cell-free plasma proteomic series.
Using reference-based leukocyte deconvolution, purified-cell profiles, gene-level decomposition of the Peters transcriptomic clock, and within-participant intervention comparisons, we show that epigenetic and transcriptomic blood clocks cycle along separate circadian immune axes.
Acute sleep and postural perturbations shifted the phase of the transcriptomic age rhythm without changing time-matched mean age.

\section{Results}\label{sec2}

\subsection{Blood epigenetic and transcriptomic clocks show daily oscillations}

To test whether predicted biological age fluctuates over 24 hours, we compiled more than 2,000 serial blood samples from seven human time-series cohorts, together with paired sleep-deprivation, sorted-cell, and plasma proteomic control datasets (Figure~1; Supplementary Table~1).
To avoid post-hoc clock selection, we scored all 31 blood-applicable DNA methylation clocks available in Biolearn\cite{ying2025} across 199 leukocyte profiles from the \"{A}mm\"{a}l\"{a} cohort\cite{ammala2025} (15 healthy men sampled every 3 hours over 45 hours).
In parallel, we scored three blood transcriptomic clocks (Peters, PASTA, and REG) across 1,856 RNA samples from six cohorts sampled every 2 to 4 hours over at least 24 hours (clock inventory and feature coverage in Supplementary Table~2).
To remove baseline age differences between individuals, we subtracted each participant's own mean predicted age and fitted a 24-hour cosine model to test for circadian rhythmicity and estimate daily peak-to-trough swing and peak timing (Methods).

\begin{figure}[tbp]
\centering
\includegraphics[width=\linewidth]{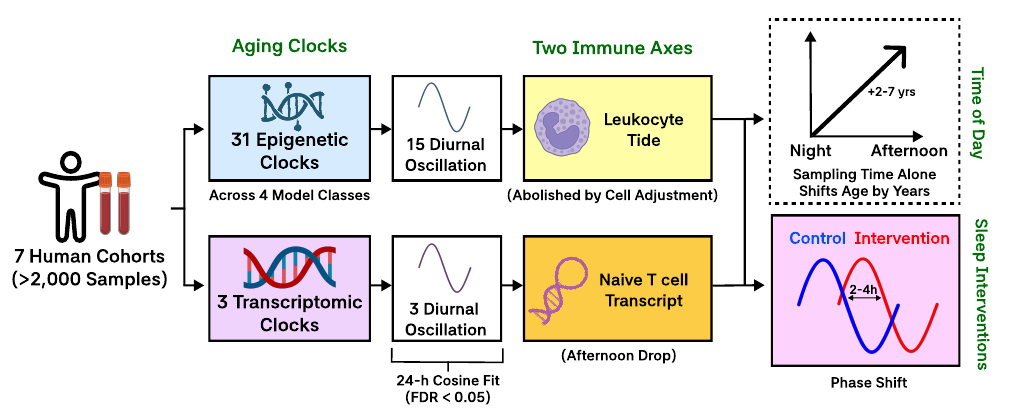}
\caption{\textbf{Study overview.}
Serial blood DNA methylation (199 profiles, 1 cohort) and RNA profiles (1,856 samples, 6 cohorts) were scored with 31 epigenetic clocks across four model classes and three transcriptomic clocks, then tested for 24-hour rhythms using participant-centered cosine models (FDR $< 0.05$). Fifteen epigenetic clocks oscillated with daily shifts in leukocyte composition and lost rhythmicity after cell-composition adjustment, whereas all three transcriptomic clocks oscillated in antiphase to an afternoon drop in naive T cell transcripts (center). On the right, unmatched sampling times within a normal day shifted predicted age by several years, while sleep and bed-rest interventions left 24-hour mean age unchanged but shifted the transcriptomic age wave by 2 to 4 hours.}
\label{fig:figure1}
\end{figure}

Fifteen of the 31 epigenetic clocks oscillated over 24 hours, including seven of the 21 age-predicting models (FDR $< 0.05$; Figure~2A; Supplementary Table~3).
Six of these age-predicting clocks (Hannum\cite{hannum2013}, PhenoAge\cite{levine2018}, HRSInCH PhenoAge\cite{higginschen2022}, Horvath 2013\cite{horvath2013}, CausAge\cite{ying2024}, and DamAge\cite{ying2024}) peaked during the day and reached a trough at night, with peak-to-trough (P--T) swings of 1.18 to 8.29 years (1.18 to 3.03 years excluding DamAge).
Two pace-of-aging and mortality scores (DunedinPoAm38\cite{belsky2020} and Zhang 10-CpG\cite{zhang2017}) followed the same daytime phase, and across all seven rhythmic age clocks the day--night cycle repeated on the second night despite total sleep deprivation (Figure~2A).

However, peak timing was not uniform across clock classes, suggesting that these oscillations depend on the biological signals each model weights and do not reflect a uniform technical artifact.
All four mitotic and telomere clocks\cite{youn2018,teschendorff2020,yang2016,lu2019dnamtl}, both single-CpG markers\cite{garagnani2012,bocklandt2011}, and one compact 18-CpG age model (GP-age A\cite{varshavsky2023}) peaked at night; for DNAmTL\cite{lu2019dnamtl}, higher nighttime values represent longer estimated telomeres and thus younger biological age at night.
Several widely used clinical models, including GrimAge\cite{lu2019grimage} (0.56 years, FDR $= 0.49$), GrimAge2\cite{lu2022grimage2} (0.86 years, FDR $= 0.12$), and DunedinPACE\cite{belsky2022} (0.009 years per year, FDR $= 0.61$), did not reach 24-hour significance in this 15-man cohort, though all three showed smaller daytime-peaking point estimates (full 31-clock statistics in Supplementary Table~3).

All three blood transcriptomic clocks (Peters, PASTA, and REG\cite{peters2015,salignon2026}) also oscillated over 24 hours across five independent RNA cohorts (FDR $< 0.05$; Figure~2B).
Unlike the epigenetic models, all three RNA clocks shared a common phase, predicting younger age at night and older age in the afternoon.
Peak-to-trough swings for Peters ranged from 3.47 to 7.06 years (largest in Braun\cite{braun2018}), while REG reached 13.07 years in M\"{o}ller-Levet\cite{mollerlevet2013} (Figure~2B).
This afternoon peak was not an artifact of fitting a symmetric cosine curve: adding a 12-hour harmonic term to allow non-sinusoidal wave shapes preserved the afternoon maximum in every control cohort (Supplementary Figure~1).

\begin{figure}[tbp]
\centering
\includegraphics[width=0.95\linewidth]{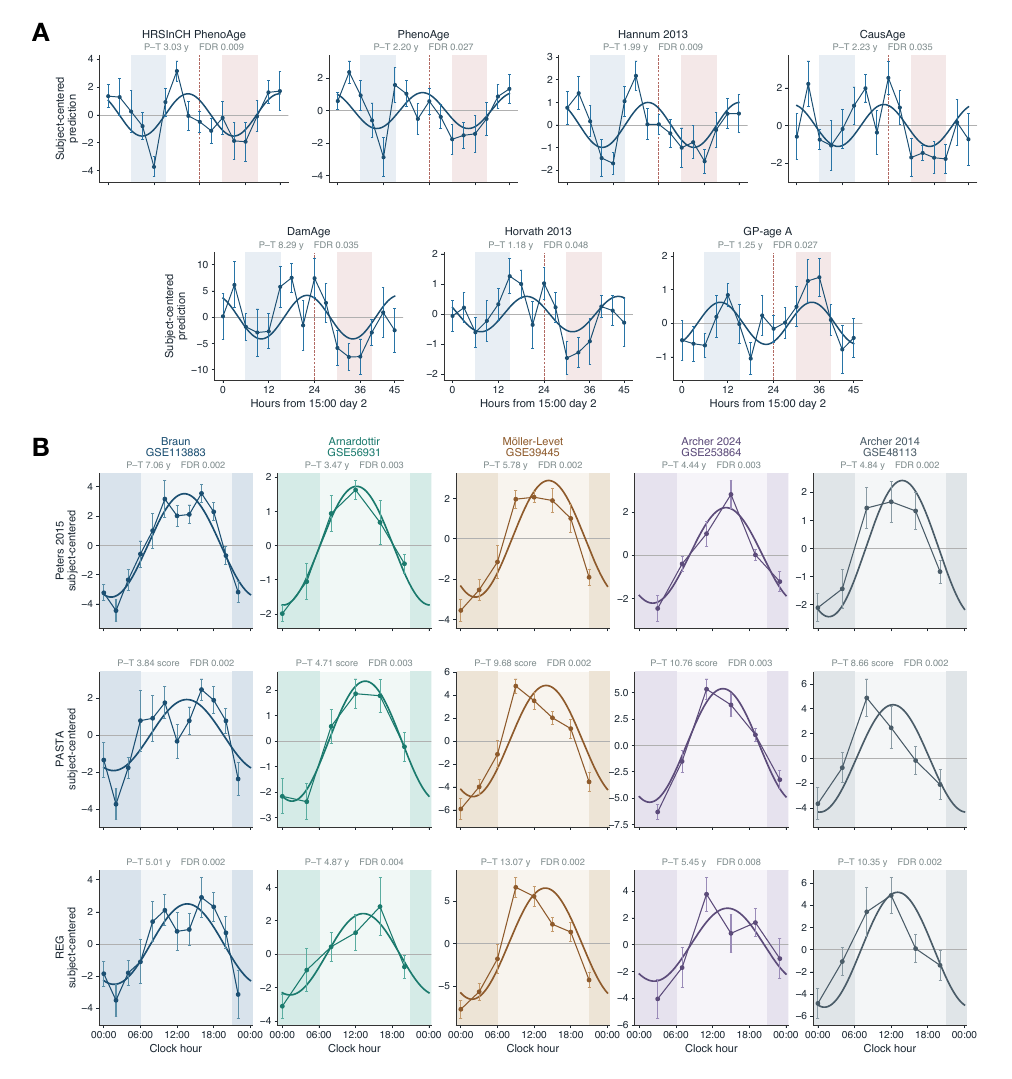}
\caption{\textbf{Blood epigenetic and transcriptomic aging clocks oscillate over 24 hours.}
\textbf{(A)} Seven year-scaled epigenetic clocks with significant 24-hour oscillations (FDR $< 0.05$) across 45 hours in the \"{A}mm\"{a}l\"{a} cohort ($n = 15$ men, 199 profiles; starting at 15:00). Light blue vertical shading (hours 6--15; 21:00--06:00) marks the first night with normal baseline sleep, light pink shading (hours 30--39; 21:00--06:00) marks the second night during total sleep deprivation, and vertical red dashed lines mark 24 hours.
\textbf{(B)} Daily profiles of the Peters 2015, PASTA, and REG transcriptomic clocks across the control arms of five blood RNA cohorts (left to right: Braun, $n = 11$; Arnardottir, $n = 14$; M\"{o}ller-Levet, $n = 26$; Archer 2024, $n = 20$; Archer 2014, $n = 22$; all FDR $< 0.05$), showing nighttime troughs and afternoon peaks. Darker vertical shading at the left and right edges of each panel (21:00--06:00, tinted to match each cohort's color) marks nighttime hours, whereas the lighter central region marks daytime.
Points connected by thin lines indicate time-point means \captionpm{} s.e.m.\@ of subject-centered predictions; thick curves show fitted 24-hour cosine models; panel headers report peak-to-trough (P--T) swing and FDR.}
\label{fig:figure2}
\end{figure}

\subsection{Daily epigenetic clock oscillations track leukocyte composition}

Because blood DNA methylation profiles a mixture of leukocyte lineages whose proportions shift between day and night, we asked whether daily cell-composition changes explain both the epigenetic clock oscillations and their split between daytime- and nighttime-peaking models.
To test this, we estimated the proportions of six major leukocyte types in the \"{A}mm\"{a}l\"{a} cohort using the Salas methylation reference panel\cite{salas2018}.
Estimated neutrophil abundance averaged 67.6\% and swung by roughly 18 percentage points daily, rising from a trough near 03:00 to a peak near 09:00 while B cells, CD4 T cells, and CD8 T cells peaked at night (Figure~3A).
Daytime-peaking epigenetic clocks closely tracked this neutrophil cycle across the 45-hour series (Figure~3B).
All eight daytime-peaking age, pace, and mortality clocks correlated positively with within-person neutrophil fraction, including five models with strong correlations (\(r = 0.69\) to \(0.93\); Supplementary Figure~2).
All seven nighttime-peaking models (the mitotic and telomere clocks, both single-CpG markers, and GP-age A) correlated negatively with neutrophils (\(r = -0.45\) to \(-0.87\)) and positively with lymphocytes (Supplementary Figure~2; Supplementary Table~3).
These opposing cell correlations also clarify the nighttime peaks: higher DNAmTL values correspond to longer estimated telomeres, meaning blood is still scored as younger at night just as in the daytime-peaking age clocks, whereas mitotic clocks rise numerically as lymphocytes return to circulation.

To test whether shifting cell proportions account for these rhythms, we adjusted each clock's predictions for individual baseline differences and the six estimated leukocyte fractions (Methods).
After this adjustment, none of the 31 clocks remained rhythmic over 24 hours (FDR $> 0.05$; Figure~3C); for example, the estimated peak-to-trough swing dropped from 1.99 to 0.54 years for Hannum and from 3.03 to 0.23 years for HRSInCH PhenoAge.
We next asked whether epigenetic clocks oscillate within a single purified cell type by scoring all 31 clocks in serial purified-neutrophil profiles from three male donors.
None of the 31 clocks showed a significant 24-hour rhythm in any individual donor or when all three donors were combined (Hannum peak-to-trough swing $= 0.28$ to $0.70$ years; Figure~3D).
In the matched neutrophil-depleted mononuclear fraction from the 52-year-old donor (GSE247197, collected across the same 72-hour series and still containing monocytes, natural killer cells, and lymphocytes), however, 12 of the 31 clocks remained rhythmic (FDR $< 0.05$).
These deconvolution and purified-cell results point to circadian immune cell trafficking as the primary driver of daily epigenetic clock oscillations.

Because principal-component (PC) clocks are widely used in clinical trials to suppress single-CpG technical noise\cite{higginschen2022}, we next scored four 78,464-CpG PC clocks (PCPhenoAge, PCHannum, PCGrimAge, and PCDNAmTL; Methods) in the \"{A}mm\"{a}l\"{a} cohort.
Instead of damping daily oscillations, PCA noise suppression sharpened leukocyte tracking across all four models (all FDR $< 0.003$; within-person neutrophil $r = 0.90$ to $0.98$ for the three age clocks and $-0.60$ for PCDNAmTL): PCPhenoAge enlarged its swing from 2.20 to 3.53 years, PCDNAmTL nearly quadrupled time-of-day variance explained ($r^2 = 20.3\%$ versus $5.5\%$, $P = 1.1 \times 10^{-9}$), and PCGrimAge became rhythmic (1.34 years, FDR $= 0.003$) where CpG-level GrimAge had not (0.56 years, FDR $= 0.49$, despite correlating with neutrophils at $r = 0.51$; Supplementary Figure~3A).
Six-cell deconvolution removed 67\% to 87\% of these PC-clock swings, leaving only sub-year residuals (0.17 to 0.59 years; FDR $= 0.031$ to $0.081$; Supplementary Figure~3B).
This shows that reducing single-CpG technical noise through PCA does not remove time-of-day confounding and can instead expose or amplify the underlying circadian leukocyte signal.

\begin{figure}[tbp]
\centering
\includegraphics[width=\linewidth]{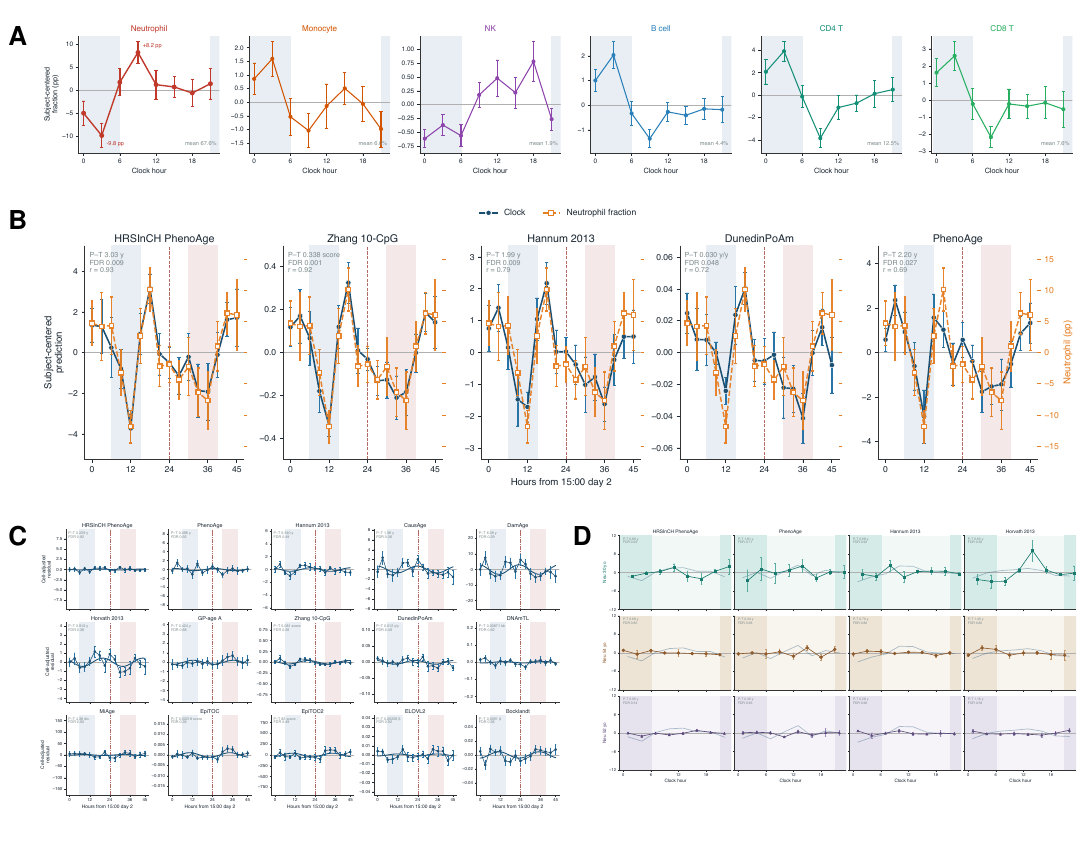}
\caption{\textbf{Daily epigenetic clock oscillations track leukocyte composition.}
\textbf{(A)} Subject-centered estimated fractions of six leukocyte lineages (percentage points, pp) across 24 hours in the \"{A}mm\"{a}l\"{a} cohort ($n = 15$ men, 199 profiles; darker shading marks nighttime, 21:00--06:00).
\textbf{(B)} Trajectories of five daytime-peaking epigenetic clocks (dark blue solid lines) overlaid with estimated neutrophil fraction (orange dashed lines) across the 45-hour \"{A}mm\"{a}l\"{a} series; insets report peak-to-trough (P--T) swing, FDR, and within-person Pearson $r$ with neutrophils.
\textbf{(C)} Cell-adjusted residuals for all 15 oscillating epigenetic clocks after controlling for individual baseline differences and the six estimated leukocyte fractions, showing fitted 24-hour cosine curves before (pale gray) and after (blue) adjustment.
\textbf{(D)} Donor-centered trajectories of four epigenetic clocks in purified neutrophils from three male donors (rows: ages 30, 54, and 52 years; GSE247193, GSE247195, and GSE83944), overlaid on the neutrophil-depleted mononuclear fraction from the 52-year-old donor (pale blue-gray trace; GSE247197), with darker edge shading marking nighttime (21:00--06:00).
Points and error bars indicate time-point means \captionpm{} s.e.m.\@ (across participants in A--C and across technical replicates or repeated days in D); in (B, C), light blue and light pink shading denote the baseline sleep night and total sleep deprivation night, respectively, and vertical red dashed lines mark 24 hours; insets in (C, D) report P--T swing and FDR.}
\label{fig:figure3}
\end{figure}

\subsection{Afternoon declines in naive T cell transcripts drive transcriptomic age oscillations}

Unlike the epigenetic clocks that tracked neutrophils, blood transcriptomic clocks peaked later in the afternoon, pointing to a distinct immune driver.
Neutrophils were not required: in neutrophil-depleted peripheral blood mononuclear cells (PBMCs) from the day-schedule arm of the Kervezee cohort\cite{kervezee2018} ($n = 8$ adults), both Peters and PASTA still oscillated over 24 hours (Peters peak-to-trough swing $= 3.21$ years; Figure~4A).
We next asked whether adjusting for the same six major leukocyte lineages (neutrophils, monocytes, natural killer cells, B cells, CD4 T cells, and CD8 T cells) would abolish the RNA rhythms as it had for all 31 epigenetic clocks.
In the densely sampled Braun whole-blood RNA-seq cohort ($n = 11$, sampled every 2 hours), adjusting for these six lineage-marker scores cut the Peters peak-to-trough swing by roughly two-thirds (from 7.06 to 2.31 years), yet Peters and REG remained significantly rhythmic (FDR $< 0.05$; Figure~4B).
Daily transcriptomic age oscillations therefore cannot be explained solely by neutrophils or coarse six-lineage cell proportions.

To identify the specific genes driving the remaining oscillation, we decomposed the linear Peters clock into individual gene contributions and ranked transcripts by how strongly they contributed to its afternoon peak.
Across cohorts, the top drivers were naive T cell markers, such as \textit{LRRN3}, \textit{CCR7}, and \textit{LEF1}, which are missed by broad pan-T cell markers (\textit{CD4} and \textit{CD8A}) that pool naive and memory subsets together.
Because Peters assigns negative weights to these naive T cell transcripts (eight top markers in total), their afternoon decline in blood pushes predicted age upward.
Across all five control cohorts, a composite score of these eight markers reached an afternoon trough directly opposite the transcriptomic age peak and correlated negatively within participants with all three RNA clocks (\(r = -0.61\) to \(-0.88\) for Peters; \(r = -0.34\) to \(-0.88\) across all clocks, all \(P < 10^{-4}\); Figure~4C).
Directly summing those eight weighted terms accounted for only 5\% to 9\% of the Peters peak-to-trough swing, yet adjusting for them eliminated significant 24-hour rhythmicity in Peters across every cohort and in the independently trained PASTA and REG clocks in Braun (FDR $= 0.96$).
These eight genes therefore serve as markers of a much larger set of naive T cell transcripts cycling together in blood.
To confirm that this result did not depend on genes ranked from Peters, we constructed a separate score from 12 other canonical naive T cell markers with no overlap with the eight-gene set (Methods; within-person $r = 0.93$ between the two scores).
Adding this independent naive T cell score to the six broad leukocyte lineage scores removed significant 24-hour rhythmicity across all three clocks in Braun (Peters swing reduced from 7.06 to 1.07 years, FDR $= 0.11$; PASTA and REG FDR $= 0.95$).
By contrast, 19 core circadian clock genes (\textit{PER1--3}, \textit{CRY1--2}, \textit{ARNTL}, \textit{CLOCK}, and related regulators; Methods) accounted for less than 2\% of the Peters peak-to-trough swing and left the rhythm intact upon adjustment, ruling out core molecular clock transcription as the main driver.

As a cell-free control, we tested whether predicted biological age also oscillates in plasma proteomics, where circulating leukocytes are absent.
We scored the 76-protein Tanaka plasma proteomic clock\cite{tanaka2018} alongside four OrganAge plasma models (Methods) across serial SomaScan profiles collected every 4 hours from six healthy men in Depner et al.\cite{depner2018}.
Neither Tanaka (P--T swing $= 1.20$ years, FDR $= 0.54$; Supplementary Figure~4) nor any of the four OrganAge models showed a significant 24-hour rhythm, consistent with a cellular origin for the daily epigenetic and transcriptomic age oscillations.

\begin{figure}[tbp]
\centering
\includegraphics[width=0.95\linewidth,height=0.63\textheight,keepaspectratio]{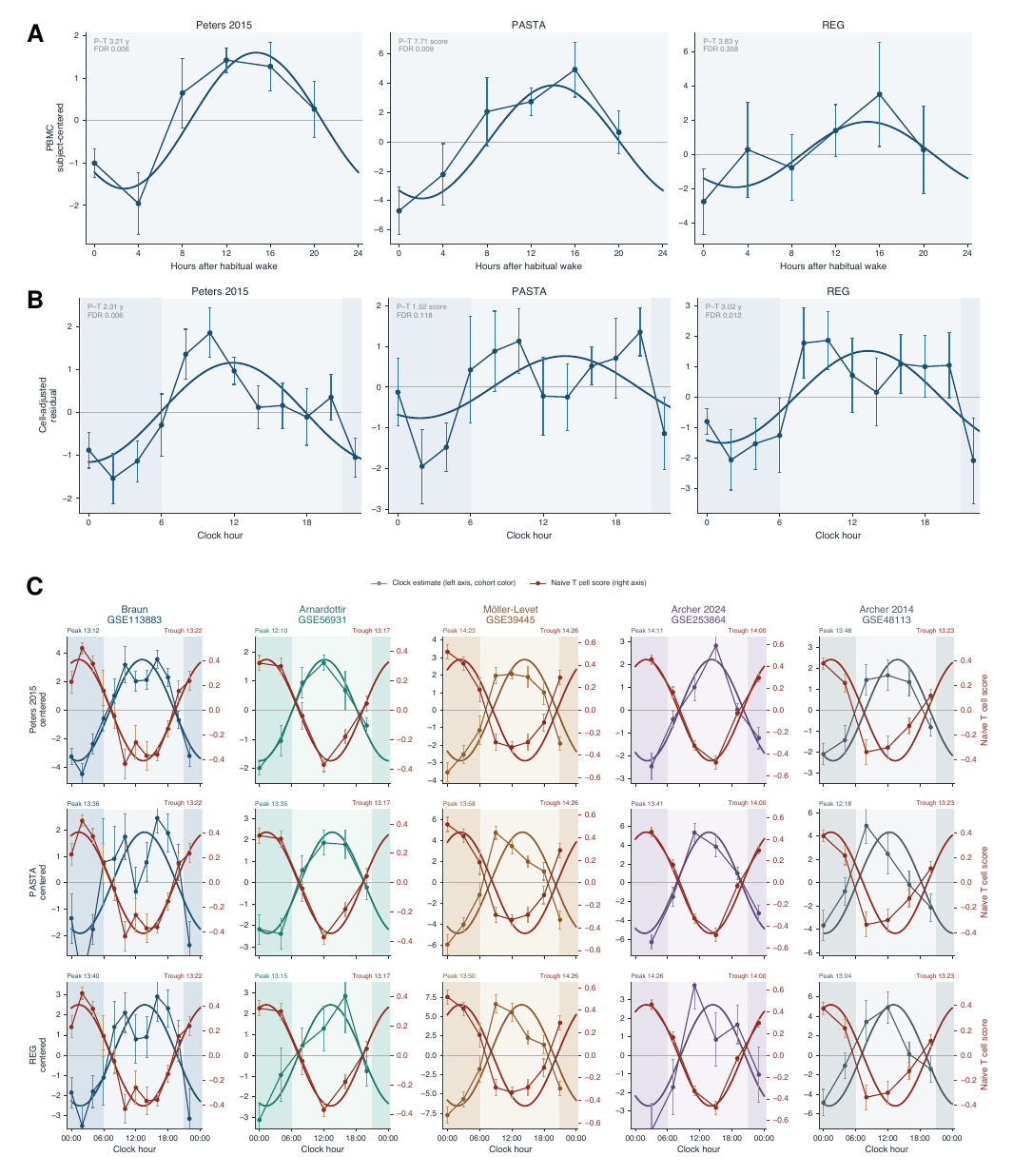}
\caption{\textbf{Daily transcriptomic clock oscillations follow naive T cell transcript dynamics.}
\textbf{(A)} Subject-centered transcriptomic clock profiles (Peters 2015, PASTA, and REG) in PBMCs from the day-schedule arm of the Kervezee cohort ($n = 8$) across hours after habitual wake.
\textbf{(B)} Cell-adjusted whole-blood transcriptomic clock residuals in the Braun cohort ($n = 11$) after controlling for individual baseline differences and six leukocyte lineage-marker expression scores.
\textbf{(C)} Subject-centered transcriptomic clock estimates (left $y$-axes, colored by cohort as in Figure~2B) overlaid with the eight-gene naive T cell score (\textit{CD248}, \textit{LRRN3}, \textit{NELL2}, \textit{CCR7}, \textit{LEF1}, \textit{CD27}, \textit{CD8B}, and \textit{IL7R}; right $y$-axes, red) across the control arms of five blood RNA cohorts (sample sizes as in Figure~2B; 7 of 8 genes in Arnardottir, where \textit{CD27} is absent on the HuRSTA array).
Points connected by thin lines indicate time-point means \captionpm{} s.e.m.\@ across participants; thick curves show fitted 24-hour cosine models; shaded regions mark scheduled sleep (hours 16--24 in A) or nighttime (21:00--06:00 in B and C).
Insets in (A, B) report 24-hour peak-to-trough (P--T) swings and FDR; panel headers in (C) report the fitted times of the clock peak and the naive T cell score trough.}
\label{fig:figure4}
\end{figure}

\subsection{Collection time can shift predicted age by years even when interventions leave mean age unchanged}

To gauge how large these daily oscillations are relative to physiological perturbations, we compared within-day collection-time shifts against acute sleep disruption and prolonged bed rest when sampling times were matched within participants.
For DNA methylation, total sleep deprivation produced no significant change in any of the 31 clocks, either across clock-hour-matched profiles in \"{A}mm\"{a}l\"{a} ($n = 15$ men) or in paired blood draws taken at 06:30 after one night of sleep deprivation versus normal sleep in the Nilsson cohort\cite{nilsson2016} ($n = 13$ men; mean Hannum difference $= -0.31$ years; Figure~5A).
Yet during the unperturbed \"{A}mm\"{a}l\"{a} baseline day alone, sampling at 12:00 instead of 03:00 increased mean Hannum age by 1.56 years (Figure~5B).

We also saw the same contrast across five blood RNA cohorts spanning sleep and postural interventions: total sleep deprivation (Arnardottir), one week of short sleep (M\"{o}ller-Levet), mistimed sleep (Archer 2014\cite{archer2014}), simulated night-shift work (Kervezee), and prolonged head-down-tilt bed rest (Archer 2024\cite{archer2024}).
When sampling times were matched, none of the three transcriptomic clocks differed significantly between intervention and control conditions after Benjamini--Hochberg adjustment\cite{benjamini1995} (Figure~5C), with mean Peters differences across all five protocols ranging from $-0.43$ years (bed rest) to $+0.61$ years (mistimed sleep).
Within the unperturbed control arm of each cohort, however, moving from nighttime to daytime sampling itself raised mean Peters age by 3.28 to 4.75 years (all $P < 0.01$; Figure~5D).

\begin{figure}[tbp]
\centering
\includegraphics[width=0.85\linewidth]{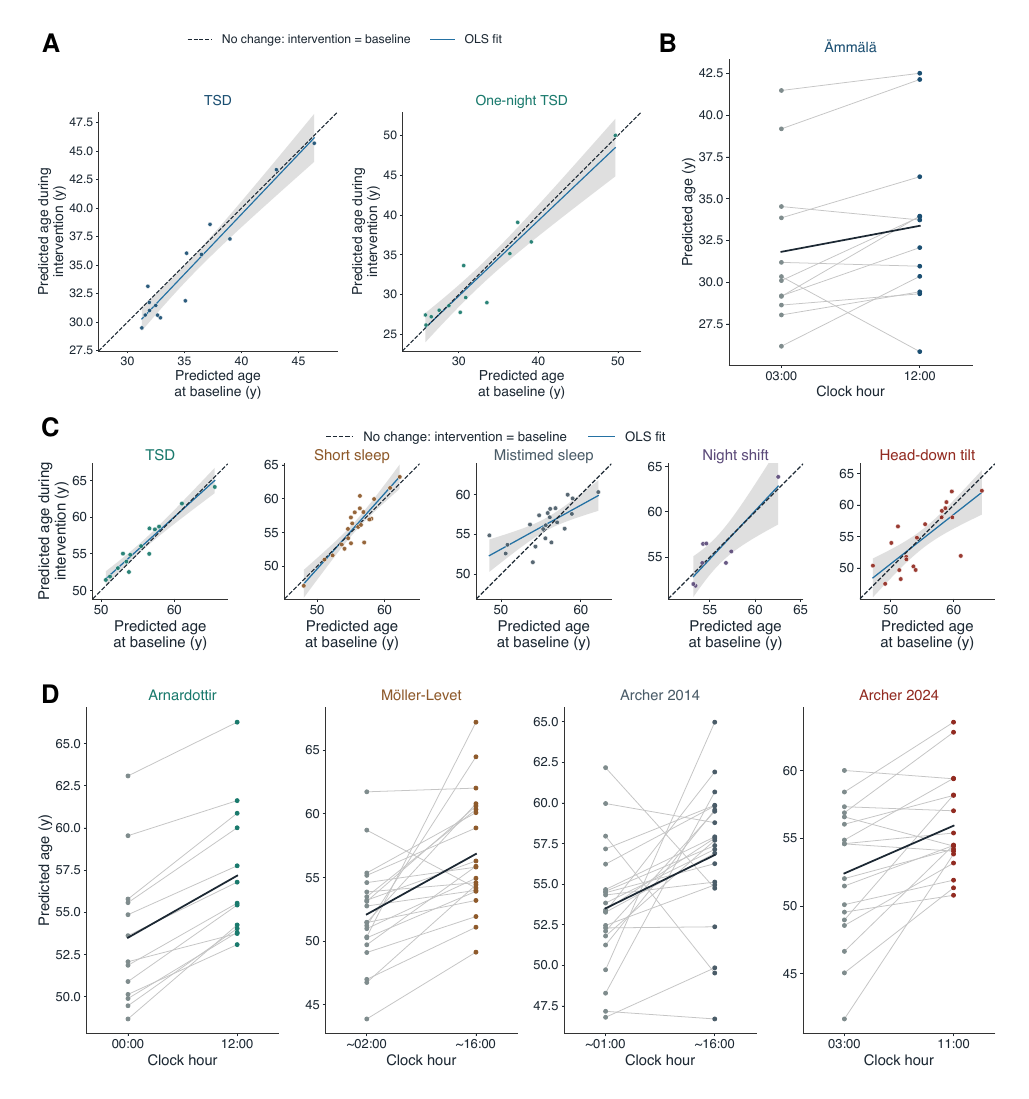}
\caption{\textbf{Collection time shifts predicted age by years, whereas matched-hour sleep and bed-rest protocols leave mean age unchanged.}
\textbf{(A)} Within-participant comparison of predicted epigenetic age (Hannum 2013, in years) between total sleep deprivation (TSD) and clock-hour-matched baseline in the \"{A}mm\"{a}l\"{a} cohort (left, $n = 15$) and after one night of TSD versus normal sleep at 06:30 in the Nilsson cohort (right, $n = 13$). Points represent individual participants; dashed lines indicate the $y = x$ identity line, and solid lines with shaded bands indicate linear fits with 95\% confidence intervals.
\textbf{(B)} Within-participant Hannum age predictions at 03:00 versus 12:00 during the unperturbed baseline day in the \"{A}mm\"{a}l\"{a} cohort ($n = 15$). Thin gray lines connect paired measurements from the same participant; the bold black line indicates the cohort mean trajectory.
\textbf{(C)} Within-participant comparison of mean predicted transcriptomic age (Peters 2015, in years) between intervention and control conditions across five RNA cohorts with paired arms: TSD (Arnardottir, $n = 14$), short sleep (5.7 h versus 8.5 h; M\"{o}ller-Levet, $n = 22$), mistimed sleep (out of phase versus in phase with melatonin; Archer 2014, $n = 21$), simulated night shift (10-h delayed versus day schedule; Kervezee, $n = 8$), and head-down-tilt bed rest (days 15--16 versus baseline; Archer 2024, $n = 20$). Points, dashed identity lines, and solid linear fits with 95\% confidence intervals are as in (A).
\textbf{(D)} Within-participant Peters transcriptomic age predictions at paired nighttime versus daytime/afternoon sampling hours within the control condition of each RNA cohort (Arnardottir, 00:00 versus 12:00; M\"{o}ller-Levet, $\sim$02:00 versus $\sim$16:00; Archer 2014, $\sim$01:00 versus $\sim$16:00; Archer 2024, 03:00 versus 11:00). Thin gray lines show individual participant trajectories; bold black lines show cohort means.}
\label{fig:figure5}
\end{figure}

\subsection{Interventions that perturb circadian timing shift the transcriptomic age oscillation itself}

Because blood transcriptomic age follows the circadian trafficking of naive T cells (Figure~4), interventions that perturb sleep timing or circadian alignment could shift or flatten the daily age wave itself.
Even when 24-hour mean age does not change, moving this circadian rhythm earlier or later would cause blood drawn at the same clock hour to fall at a different point on the curve, creating an apparent age change.
We therefore tested whether these sleep and bed-rest protocols alter the timing or peak-to-trough swing of the 24-hour transcriptomic age oscillation.
In the Archer 2014 cohort ($n = 21$ paired participants), sleeping out of phase with endogenous melatonin delayed the daily age wave by 2.3 to 4.2 hours across all three clocks (all FDR $< 0.05$; Figure~6A): the Peters peak shifted from 13:51 to 16:11 (a 2.3-hour delay; 95\% confidence interval [CI], 0.1 to 4.4 hours; $P = 0.022$), while PASTA and REG shifted later by 3.2 hours ($P = 0.009$) and 4.2 hours ($P = 0.006$).
Surprisingly, prolonged head-down-tilt bed rest in the Archer 2024 cohort ($n = 20$ men) shifted the wave in the opposite direction, advancing all three clocks by 1.7 to 2.5 hours without changing the Peters peak-to-trough swing ($\Delta = +0.29$ years; $P = 0.71$; Figure~6B): the Peters peak moved 2.5 hours earlier, from 14:11 to 11:43 (95\% CI, 1.4 to 3.5 hours; $P = 0.0007$), while PASTA and REG advanced by 1.7 hours ($P = 0.001$) and 1.9 hours ($P = 0.026$).

Circadian misalignment also tended to dampen the Peters peak-to-trough swing, though less consistently than it shifted phase (Figure~6C).
During mistimed sleep ($n = 21$), the Peters peak-to-trough swing fell by more than half, from 5.34 to 2.49 years ($\Delta = -2.84$ years; 95\% CI, $-5.27$ to $-0.49$; $P = 0.027$).
Short sleep (M\"{o}ller-Levet, $n = 22$) and simulated night-shift work (Kervezee, $n = 8$; 3.21 to 1.53 years, $P = 0.16$) showed smaller or non-significant reductions in the same direction (Figure~6C).

Because the baseline Peters curve rises most steeply during morning hours, these phase and waveform shifts altered predicted age even at a fixed clock hour.
At 09:00, for example, the fitted Peters curve was 1.32 years higher during bed rest and 1.17 years lower during mistimed sleep, despite no change in 24-hour mean age.

\begin{figure}[tbp]
\centering
\includegraphics[width=0.85\linewidth]{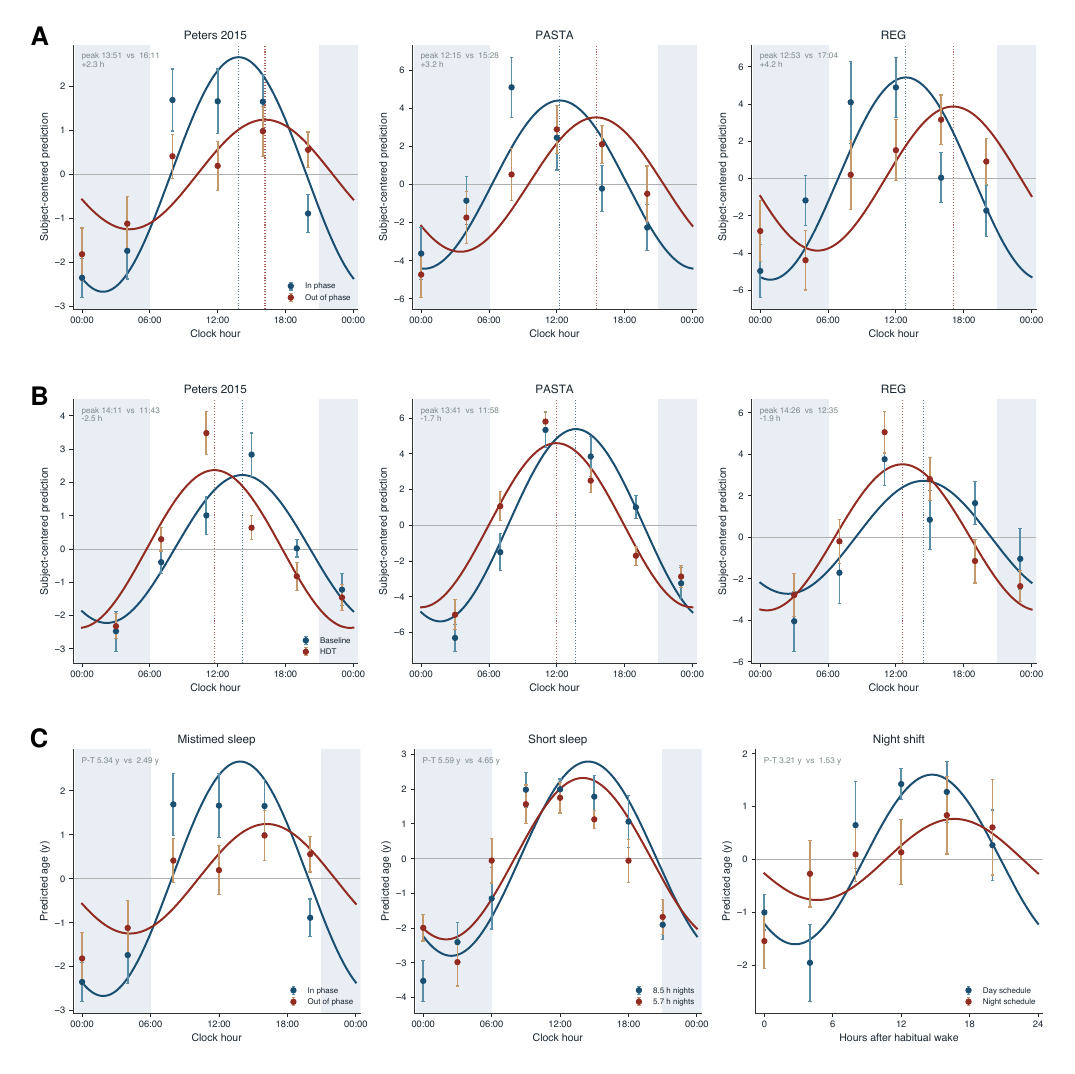}
\caption{\textbf{Interventions that perturb circadian timing shift or dampen the transcriptomic age oscillation.}
\textbf{(A)} Phase delay across the Peters 2015, PASTA, and REG clocks during sleep scheduled out of phase (red) versus in phase (blue) with melatonin in the Archer 2014 cohort ($n = 21$ paired participants).
\textbf{(B)} Phase advance across all three transcriptomic clocks during head-down-tilt (HDT) bed rest (red) compared with baseline (blue) in the Archer 2024 cohort ($n = 20$ men). Vertical dashed lines in (A) and (B) indicate fitted peak times.
\textbf{(C)} Peak-to-trough swing attenuation of fitted Peters 2015 curves in control (blue) versus intervention (red) conditions across mistimed sleep (Archer 2014, $n = 21$), short sleep (M\"{o}ller-Levet, 8.5 h versus 5.7 h nights, $n = 22$), and simulated night shift (Kervezee, day versus night schedule, $n = 8$).
Points and error bars show time-point means \captionpm{} s.e.m.\@ across participants of subject-centered predictions; solid lines show fitted 24-hour cosine curves; shaded regions denote nighttime or scheduled sleep intervals.
Insets report fitted peak times and phase shifts in (A, B) and peak-to-trough (P--T) swings in (C).}
\label{fig:figure6}
\end{figure}

\section{Discussion}\label{sec12}

Our results show that predicted biological age in peripheral blood varies by several years over 24 hours through two separate circadian immune processes.
Epigenetic clocks followed the daily balance between myeloid and lymphoid leukocytes, whereas transcriptomic clocks tracked an afternoon decline in naive T cell-associated transcripts.
We detected no corresponding 24-hour rhythm in cell-free plasma proteomics.
Core circadian clock genes also contributed minimally to the transcriptomic oscillation.
When sampling hours were matched within participants, none of the five sleep-disruption or bed-rest protocols altered mean predicted age, yet mistimed sleep and head-down-tilt bed rest shifted the transcriptomic age peak by roughly 2 to 4 hours.

For DNA methylation clocks, daily oscillations arise because models trained on cross-sectional blood aging inherit the immune signature of aging itself.
Because human aging and mortality risk are accompanied by myeloid-biased hematopoiesis\cite{pang2011} and higher neutrophil-to-lymphocyte ratios\cite{fest2019}, clocks trained on age, morbidity, mortality, or pace of aging score blood as older during the daytime surge in neutrophils and younger at night when lymphocytes return.
DNAmTL follows the same biological direction, predicting shorter telomeres by day and longer telomeres at night, whereas mitotic clocks and single-CpG markers peak numerically at night as lymphoid fractions rise.
An earlier study reported residual 24-hour periodicity in some epigenetic clocks after cell-count adjustment and in isolated neutrophils\cite{koncevicius2024}.
When we re-analyzed those same three purified-neutrophil datasets, none of the 31 clocks passed multiple-testing correction in any individual donor or when pooled across donors (pooled Hannum, PhenoAge, and HRSInCH PhenoAge swings of 0.14 to 0.23 years; all FDR $> 0.51$), even though 12 of 31 clocks remained rhythmic in the matched mononuclear remainder from the 52-year-old donor.
Two methodological differences explain why the apparent neutrophil signal disappears.
Treating same-hour technical replicates as independent observations instead of averaging them inflates significance in the 24-hour series (shifting GSE247193 from 0 to 5 FDR-significant clocks).
Once replicates are averaged and adjusted across all 31 clocks, the few nominal single-donor fluctuations fall below technical replicate noise, peak at inconsistent or opposite hours across donors, and vanish upon pooling.
Although three donors cannot exclude small donor-specific or non-neutrophil intrinsic rhythms, the multi-year daily swings seen in mixed blood stem primarily from shifting leukocyte proportions.

Blood transcriptomic clocks peaked later in the afternoon and remained rhythmic in neutrophil-depleted PBMCs.
Broad leukocyte lineage-marker scores (neutrophils, monocytes, natural killer cells, B cells, CD4 T cells, and CD8 T cells) accounted for roughly two-thirds of the whole-blood Peters peak-to-trough swing.
The residual whole-blood signal in Peters and REG disappeared once we regressed on naive T cell markers such as \textit{LRRN3}, \textit{CCR7}, and \textit{LEF1}.
Thymic involution and contraction of the naive T cell pool reduce these transcripts across adult life\cite{peters2015,fraser2024}, explaining why blood RNA clocks assign them negative weights.
Over 24 hours, naive T cells leave blood during the day and return at night\cite{dimitrov2009}.
Coarse T cell adjustment with \textit{CD4} and \textit{CD8A} pools naive and memory subsets together\cite{filippov2024} and only partly captures this daytime egress, while core clock transcripts carried less than 2\% of the Peters peak-to-trough swing.

Unmatched daytime and nighttime blood draws can thus introduce multi-year shifts that exceed treatment effects reported in many nutritional, behavioral, and pharmacological longevity trials\cite{sehgal2026,li2026cosmos}.
Vulnerability to collection time varied across epigenetic models, with Hannum, PhenoAge, HRSInCH PhenoAge, CausAge, and DamAge swinging by 2.0 to 8.3 years peak to trough.
Although CpG-level GrimAge, GrimAge2, and DunedinPACE did not reach 24-hour significance in this 15-man cohort, they should not be treated as exempt from time-of-day confounding: all three still correlated positively with within-person neutrophil fraction (GrimAge $r = 0.51$, GrimAge2 $r = 0.70$, DunedinPACE $r = 0.29$; all $P < 10^{-4}$; Supplementary Table~3), indicating that single-CpG array noise and modest sample size likely masked smaller daytime swings in young men.
Consistent with this, switching to principal-component clocks to suppress technical probe noise did not remove circadian vulnerability.
Because the top variance axes of whole-blood DNA methylation capture myeloid-versus-lymphoid composition, PCA strips away technical error while concentrating biological leukocyte confounding, enlarging the PhenoAge swing to 3.53 years and exposing a 1.34-year oscillation in PCGrimAge ($r = 0.98$ with neutrophils) that was masked at the single-CpG level.
With technical noise minimized, small sub-year residuals (0.17 to 0.59 years) also remained detectable after coarse six-cell adjustment, likely reflecting finer immune subsets such as naive versus memory lymphocytes.
Standardizing venipuncture to a fixed wall-clock hour reduces baseline diurnal noise, but it does not protect against circadian phase shifts.
Because blood transcriptomic clocks peak in the early afternoon, standard fasting morning clinic hours (07:00 to 10:00) fall directly on the steepest rising slope of the daily RNA wave (while neutrophil-sensitive epigenetic clocks are simultaneously ascending toward their late-morning peak).
As a result, any intervention that shifts internal circadian phase by 2 to 3 hours, including changes in sleep schedules, light exposure, meal timing, or exercise timing, moves a fixed morning draw onto a different point along that ramp and can produce more than a year of apparent aging or rejuvenation even when 24-hour mean biological age is unchanged.
Longitudinal trials, especially those testing lifestyle or behavioral interventions capable of shifting circadian timing, should pair fixed-hour sampling with circadian phase markers and use immune deconvolution that separates naive from memory lymphocytes.

Although phase relationships and immune correlates replicated across cohorts, individual time-series studies were modest in size ($n = 6$--$26$), several enrolled only young or middle-aged men, and peak-to-trough swings varied across platforms (for example, 3.47 to 7.06 years for Peters) owing to differences in assay dynamic range and sampling density.
Because thymic output, naive T cell pools, and circadian hormone amplitudes vary with age, sex, and chronic inflammation\cite{pido2001,marquez2020}, daily clock swings may differ in older adults, women, and patient populations.
Our cell-free proteomic control also relied on a single six-man SomaScan dataset covering 53 of the 76 Tanaka proteins and cannot exclude subtler oscillations on broader Olink or SomaScan panels.
Extending serial multi-omic blood sampling to larger, more diverse cohorts paired with flow cytometry or single-cell RNA sequencing will directly separate diurnal leukocyte trafficking from within-subtype transcriptional changes and establish whether circadian correction improves biological age tracking in clinical trials.

\clearpage

\section{Methods}\label{sec:methods}

\subsection{Datasets and preprocessing procedures}

Publicly available within-subject time-series datasets of human blood DNA methylation, blood RNA, and cell-free plasma proteins were obtained from the Gene Expression Omnibus, ArrayExpress, the Open Science Framework, and Figshare. Cohort accessions, tissue types, assay platforms, sampling schedules, quality-controlled sample counts, and experimental conditions are summarized in Supplementary Table~1. All source studies obtained institutional ethics approval and informed consent, and only de-identified public data were analyzed; no statistical methods were used to predetermine sample sizes.

DNA methylation cohorts comprised serial leukocyte MethylationEPIC v1 profiles from 15 healthy men sampled every 3 hours over 45 hours in \"{A}mm\"{a}l\"{a} et al.\cite{ammala2025} (199 profiles); whole-blood Illumina 450K profiles collected at 06:30 after normal sleep and after one night of total sleep deprivation in Nilsson et al.\cite{nilsson2016} (E-MTAB-4664; 13 paired men after excluding one failed array); and purified-neutrophil series from three male donors (GSE247193\cite{koncevicius2024}, GSE247195\cite{koncevicius2024}, and GSE83944\cite{oh2019}) together with the neutrophil-depleted mononuclear fraction from the 52-year-old donor of GSE83944 (GSE247197\cite{koncevicius2024}). Raw intensity files from \"{A}mm\"{a}l\"{a} and Nilsson were mapped using the probe annotations of Zhou et al.\cite{zhou2017} and converted to beta values as $M/(M + U + 100)$ from methylated ($M$) and unmethylated ($U$) intensities; the remaining methylation datasets were analyzed from their deposited beta matrices.

Blood RNA analyses covered six within-subject cohorts: whole-blood RNA sequencing every 2 hours for 28 hours in Braun et al.\cite{braun2018} (GSE113883; 11 adults); whole-blood HuRSTA microarrays collected every 4 hours across baseline sleep--wake and 38 hours of total sleep deprivation in Arnardottir et al.\cite{arnardottir2014} (GSE56931; 14 adults); leukocyte Agilent microarrays sampled every 3 hours during constant routines after one week of 8.5-hour versus 5.7-hour sleep opportunities in M\"{o}ller-Levet et al.\cite{mollerlevet2013} (GSE39445; 26 adults) and every 4 hours during sleep scheduled in phase versus out of phase with endogenous melatonin in Archer et al.\ 2014\cite{archer2014} (GSE48113; 22 adults); whole-blood Agilent microarrays sampled every 4 hours across clinic baseline, 60 days of $-6^{\circ}$ head-down-tilt bed rest, and recovery in Archer et al.\ 2024\cite{archer2024} (GSE253864; 20 men); and PBMC Clariom S microarrays collected every 4 hours on a day schedule versus a 10-hour delayed shift schedule in Kervezee et al.\cite{kervezee2018} (GSE107537; 8 adults). Cell-free plasma proteomics were analyzed in SomaScan profiles (1,129 aptamers; 78 samples) from Depner et al.\cite{depner2018} (Figshare 5752650), collected from six healthy men every 4 hours over 24 hours during circadian alignment and simulated night-shift misalignment, with the first draw (1 hour after habitual waking) assigned to 08:00 as in the original report.

\subsection{Aging clock scoring}

Thirty-one published DNA methylation clocks were calculated in Biolearn (v0.9.1)\cite{ying2025} from published model coefficients, imputing missing CpGs against Biolearn's default SeSAMe 450K reference (pre-imputation CpG coverage in Supplementary Table~2). For interpretation across output scales, the 31 models were grouped into four classes: 21 year-scaled age-predicting clocks (first-generation chronological, second-generation morbidity or mortality, causality, stochastic, and compact GP-age models), four pace-of-aging and composite score models (DunedinPACE, DunedinPoAm38, Zhang 10-CpG, and Stochastic Z), four mitotic and telomere clocks (EpiTOC, EpiTOC2, MiAge, and DNAmTL), and two single-CpG methylation markers (Garagnani ELOVL2 and Bocklandt). Clocks requiring chronological age or sex, including GrimAge and GrimAge2, used recorded sex and individual ages where provided (as in Nilsson) and the published cohort mean age otherwise; such cohort- or array-level constants shift baseline intercepts without affecting within-person changes.
As a follow-up sensitivity analysis in \"{A}mm\"{a}l\"{a}, four 78,464-CpG principal-component clocks from Higgins-Chen et al.\cite{higginschen2022} (PCPhenoAge, PCHannum, PCGrimAge, and PCDNAmTL) were scored using pyaging (v0.5.2) directly from the 199 canonical MethylationEPIC v1 profiles (all 78,464 required CpGs measured with zero missing values; cohort mean age 23.7 years and male sex supplied for PCGrimAge as above) and tested with the same participant-centered 24-hour cosine model, within-person neutrophil correlations, six-cell adjustment, and four-clock Benjamini--Hochberg FDR correction.

Three blood transcriptomic clocks (Peters 2015\cite{peters2015}, PASTA, and REG\cite{salignon2026}) were scored in Biolearn (v0.9.1) after mapping probes to gene symbols or Ensembl identifiers and averaging multiple probes per gene (gene coverage in Supplementary Table~2). For the Peters clock, $\log_2$-scaled array matrices (HuRSTA, Clariom S, and the Agilent datasets GSE39445, GSE48113, and GSE253864) were converted back to linear scale ($2^x$) before applying Biolearn's quantile normalization, $\log_2(x + 1)$ transformation, and probe- and sample-wise centering across observed genes without imputation. PASTA and REG were computed from within-sample rank-transformed expression across their shared 8,113-gene list, substituting the dataset-wide median of observed clock genes for unmeasured genes.

Plasma proteomic age was estimated using the published 76-protein Tanaka linear model\cite{tanaka2018,tanaka2020} on natural-log SomaScan relative fluorescence units matched by aptamer identifier (53 of 76 proteins measured; unmeasured proteins omitted, restricting comparisons to within-person differences). Four Biolearn OrganAge plasma models\cite{oh2023} (organismal, conventional, liver, and immune), trained on Olink data and mapped to SomaScan by gene symbol, were scored in parallel; none showed a significant 24-hour rhythm after FDR adjustment.

\subsection{Analysis of 24-hour oscillations}

Within each cohort and condition, clock predictions were centered on each participant's mean ($y_{ij}$) and fitted by ordinary least squares to a 24-hour harmonic model,
\begin{equation}\label{eq:cosinor}
y_{ij}
=
\alpha \cos\left(\frac{2\pi t_{ij}}{24}\right)
+
\beta \sin\left(\frac{2\pi t_{ij}}{24}\right)
+
\varepsilon_{ij},
\end{equation}
where $t_{ij}$ is sampling time in hours for participant $i$ at draw $j$. Cosine amplitude was calculated as $A = \sqrt{\alpha^2 + \beta^2}$, peak-to-trough (P--T) swing as $2A$ (in each clock's native units), and acrophase as the time of the fitted maximum on $[0, 24)$. Waveform asymmetry in the control RNA cohorts was checked by adding a 12-hour harmonic ($\cos(2\pi t_{ij}/12)$ and $\sin(2\pi t_{ij}/12)$) to equation~\eqref{eq:cosinor} (Supplementary Figure~1).

Primary epigenetic rhythm analyses used all 199 \"{A}mm\"{a}l\"{a} profiles across 45 hours, and transcriptomic rhythm screens used the baseline or unperturbed control arm of each RNA cohort (indexing time as hours after habitual waking modulo 24 in Kervezee). Both sampling days of the Depner plasma series were pooled on the relative clock-hour axis (78 samples); fitting the circadian-alignment day alone gave a comparable result (P--T swing $= 1.16$ years, FDR $= 0.81$). Rhythmicity in the 31 DNA methylation clocks was tested by 24-hour harmonic likelihood-ratio ($F$) tests of equation~\eqref{eq:cosinor} against the intercept-only model and confirmed with within-participant time permutations. Rhythmicity in the blood RNA and plasma proteomic series was tested by permuting sampling times within each participant (499 shuffles) while holding clock values and participant labels fixed, refitting equation~\eqref{eq:cosinor}, and computing empirical $P$ values as $(b + 1)/500$, where $b$ is the number of shuffles with fitted amplitude at least as large as observed. Benjamini--Hochberg FDR correction\cite{benjamini1995} was applied across clocks within each modality (31 epigenetic, three transcriptomic, or five proteomic clocks).

\subsection{Leukocyte composition and purified-cell controls}

Relative proportions of neutrophils, monocytes, natural killer cells, B cells, CD4 T cells, and CD8 T cells were estimated from methylation beta matrices using the Salas six-cell reference deconvolution\cite{salas2018} in Biolearn. Within-person correlations between clock estimates and cell fractions in \"{A}mm\"{a}l\"{a} were computed as Pearson correlations on participant-centered values.

For cell-composition adjustment in \"{A}mm\"{a}l\"{a}, each clock's predictions were regressed by ordinary least squares on participant fixed effects and the estimated leukocyte fractions, and the residuals were tested with equation~\eqref{eq:cosinor} and within-participant time permutation. In the purified-neutrophil and matched mononuclear-remainder time series (GSE83944, GSE247193, GSE247195, and GSE247197), technical replicates at the same clock hour were averaged before rhythm fitting; the three neutrophil donors were evaluated individually and in a pooled donor-centered analysis permuting sampling times within donor.

\subsection{Transcriptomic lineage modules and gene-level decomposition}

Broad leukocyte lineages in the blood RNA datasets were summarized from canonical marker transcripts selected to avoid overlap with the largest naive T cell weights in the Peters clock: neutrophils (\textit{FCGR3B}, \textit{CSF3R}, \textit{CXCR1}, \textit{CXCR2}, \textit{FPR1}, \textit{CEACAM8}, \textit{FFAR2}), monocytes (\textit{CD14}, \textit{CSF1R}, \textit{FCN1}, \textit{CD163}), natural killer cells (\textit{NCAM1}, \textit{NCR1}, \textit{KLRD1}, \textit{KLRC1}), B cells (\textit{CD19}, \textit{MS4A1}, \textit{CD79A}, \textit{CD79B}), CD4 T cells (\textit{CD4}, \textit{CD40LG}), and CD8 T cells (\textit{CD8A}). Within each cohort, expression values were $z$-scored across samples and averaged within each marker set. Clock predictions in whole blood (Braun) were regressed on participant fixed effects and all six lineage scores, and the residuals were tested for 24-hour rhythmicity.

Because the Peters clock is a linear combination of preprocessed gene expression values, each prediction decomposes into gene-wise terms $w_g x_g$, where $w_g$ is the published regression weight and $x_g$ is the preprocessed expression of gene $g$. Fitting equation~\eqref{eq:cosinor} to each gene's weighted trajectory gave its harmonic amplitude $A_g$ and acrophase $\phi_g$, and genes were ranked by phase-aligned amplitude $A_g \cos[2\pi(\phi_g - \phi_{\mathrm{Peters}})/24]$, which projects each transcript's oscillation onto the fitted peak phase $\phi_{\mathrm{Peters}}$ of the full Peters prediction. Using this decomposition, we examined eight top naive T cell transcripts (\textit{CD248}, \textit{LRRN3}, \textit{NELL2}, \textit{CCR7}, \textit{LEF1}, \textit{CD27}, \textit{CD8B}, and \textit{IL7R}; seven in Arnardottir, where \textit{CD27} is absent on the HuRSTA array) and 19 core circadian clock genes (\textit{PER1}, \textit{PER2}, \textit{PER3}, \textit{CRY1}, \textit{CRY2}, \textit{ARNTL}, \textit{CLOCK}, \textit{NR1D1}, \textit{NR1D2}, \textit{RORA}, \textit{RORC}, \textit{DBP}, \textit{TEF}, \textit{HLF}, \textit{NFIL3}, \textit{BHLHE40}, \textit{BHLHE41}, \textit{TIMELESS}, and \textit{NPAS2}). For each gene set, we computed the share of the full Peters peak-to-trough swing carried by the summed terms ($\sum_g w_g x_g$) and regressed full Peters predictions on participant fixed effects and the candidate genes' expression values before retesting the residuals for a 24-hour rhythm. To test whether the naive T cell adjustment depended on genes ranked by Peters weights, we also evaluated an independent 12-gene canonical naive T cell score (\textit{TCF7}, \textit{SELL}, \textit{MAL}, \textit{BACH2}, \textit{ACTN1}, \textit{FOXP1}, \textit{NOSIP}, \textit{BCL2}, \textit{THEMIS}, \textit{PASK}, \textit{FHIT}, and \textit{LDHB}; zero overlap with the eight Peters-ranked markers) added alongside the six broad lineage scores in Braun across Peters, PASTA, and REG, and repeated the eight-gene adjustment on PASTA and REG. Within-person tracking between each transcriptomic clock and the composite naive T cell expression score (mean $z$-scored expression across the naive T cell markers) was quantified by Pearson correlation on participant-centered values.

\subsection{Intervention and time-of-day comparisons}

Within-participant mean differences between intervention and control conditions were tested against zero using two-sided one-sample $t$-tests with Benjamini--Hochberg correction across clocks per cohort. Where protocols sampled fixed wall-clock hours, observations were paired at matching clock hours within each participant so that unequal sampling grids could not introduce time-of-day bias: total sleep deprivation versus baseline in \"{A}mm\"{a}l\"{a} and Arnardottir, and days 15--16 of head-down-tilt bed rest versus the final baseline day in Archer 2024 (averaging same-hour replicates first and weighting matched hours equally per participant). In Nilsson, both sleep and sleep-deprivation samples were drawn at 06:30. In constant-routine and shift studies sampled across full behavioral cycles, participant-level condition means were compared among individuals completing both arms in M\"{o}ller-Levet (5.7-hour versus 8.5-hour sleep opportunities), Archer 2014 (out-of-phase versus in-phase sleep), and Kervezee (delayed shift versus day schedule, alongside a matched contrast aligned by hours after habitual waking). Control-arm time-of-day contrasts paired nighttime and daytime/afternoon draws from participants observed at both times: 03:00 versus 12:00 in \"{A}mm\"{a}l\"{a}, 00:00 versus 12:00 in Arnardottir, 03:00 versus 11:00 in Archer 2024, approximately 02:00 versus 16:00 in M\"{o}ller-Levet, and approximately 01:00 versus 16:00 in Archer 2014.

Changes in the 24-hour transcriptomic waveform were evaluated by fitting equation~\eqref{eq:cosinor} separately to the control and intervention arms among participants observed in both conditions and taking intervention-minus-control differences in peak-to-trough swing and acrophase. Percentile 95\% confidence intervals (2.5th and 97.5th percentiles) were obtained by bootstrap resampling of participants with replacement (9,999 resamples), accounting for 24-hour periodicity in phase differences. Condition blocks were randomly swapped within each participant (9,999 permutations) to obtain two-sided $P$ values for peak-to-trough swing and phase shifts and a one-sided omnibus $P$ value from the Euclidean distance between the two conditions' $(\alpha, \beta)$ coefficient vectors, with Benjamini--Hochberg adjustment across the three clocks for each test.

\subsection{Statistical analysis}

Analyses were performed in Python using Biolearn (v0.9.1)\cite{ying2025}, statsmodels (v0.14.6)\cite{seabold2010}, and SciPy (v1.17.1)\cite{virtanen2020}, and plots were generated with Matplotlib\cite{hunter2007}. Parametric contrasts and bootstrap or permutation tests of peak-to-trough swing and phase differences were two-sided, whereas omnibus permutation tests of harmonic amplitude or $(\alpha, \beta)$ vector distance were one-sided. Multiple-testing correction used the Benjamini--Hochberg method across the clock or test families specified above, with significance defined at FDR $< 0.05$.

\section*{Data availability}

All datasets analyzed in this study are publicly available through the Gene Expression Omnibus (GEO), ArrayExpress, the Open Science Framework (OSF), and Figshare. Dataset accession identifiers, cohort characteristics, and sampling schedules are provided in Supplementary Table~1.

\section*{Code availability}

The analysis code used in this study is available at \url{https://anonymous.4open.science/r/oscillation_analysis-10D3/}.

\section*{Funding}

No specific funding was received for this study.

\section*{Acknowledgements}

We thank the investigators of the original studies for making their datasets publicly available.

\end{document}

\pagenumbering{arabic}
\setcounter{page}{1}
\pagestyle{plain}
\setcounter{table}{0}
\setcounter{figure}{0}
\renewcommand{\tablename}{Supplementary Table}
\captionsetup[table]{font=small,labelfont=bf,labelsep=colon,justification=raggedright,singlelinecheck=false,skip=8pt}
\newcolumntype{Y}{>{\raggedright\arraybackslash}X}
\newcommand{\cohorttable}[1]{\begin{center}\textbf{#1}\end{center}}
\newcommand{\tablenote}[1]{\par\smallskip{\footnotesize\raggedright\noindent #1\par}}
\begin{center}
{\Large\bfseries Supplementary Materials\par}
\vspace{5pt}
{\large Circadian immune rhythms shape daily oscillations in human biological age\par}
\vspace{5pt}
Su Young Lim and Wei Qiu\par
{\small Correspondence: \href{mailto:sl256@rice.edu}{sl256@rice.edu}; \href{mailto:wq8@rice.edu}{wq8@rice.edu}\par}
\end{center}
\section*{Supplementary Figures}
\setcounter{figure}{0}
\captionsetup[figure]{labelformat=suppfig,labelsep=period,font=small,skip=8pt}

\begin{center}
\includegraphics[width=\linewidth,height=0.62\textheight,keepaspectratio]{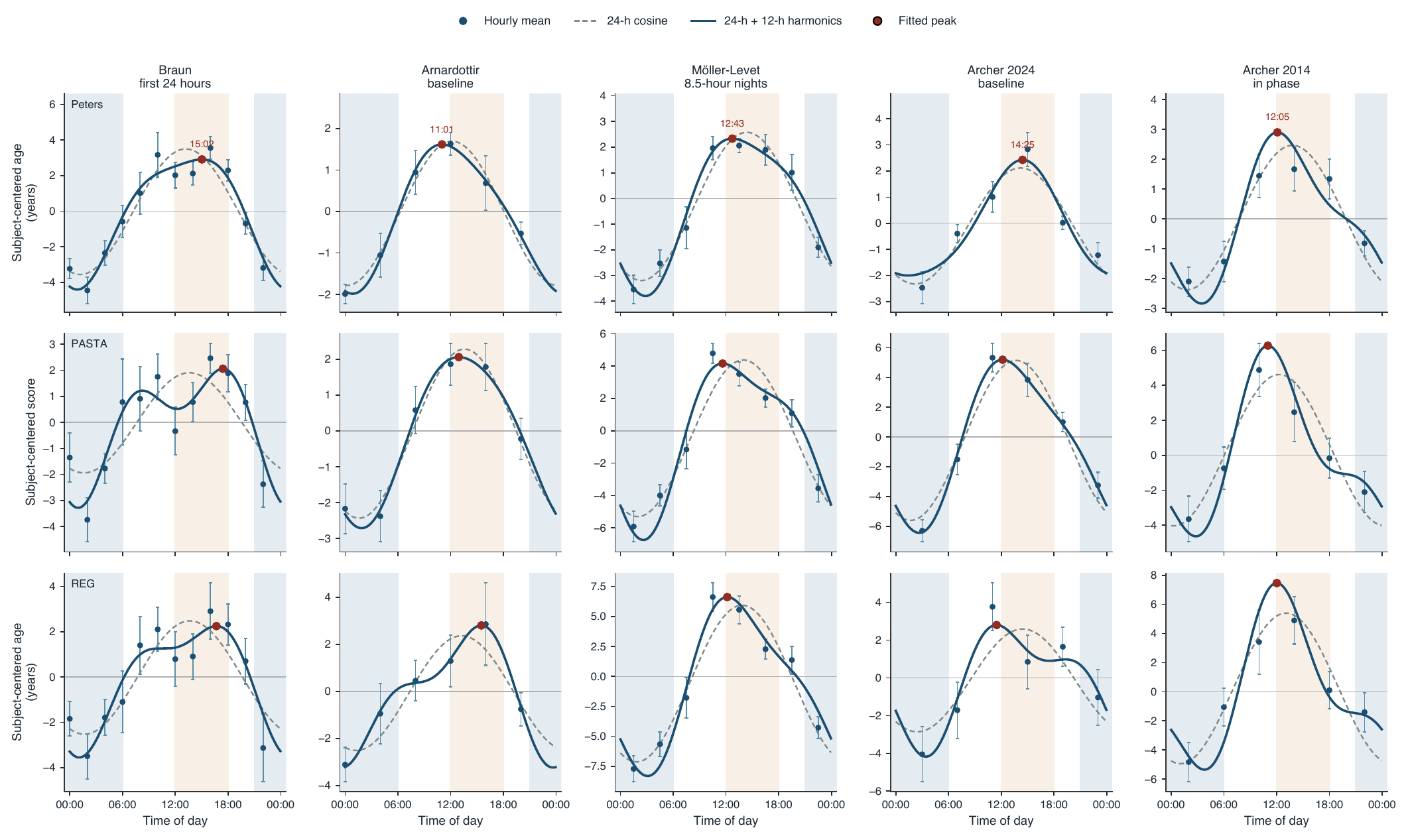}
\captionof{figure}{\textbf{Two-harmonic (24-h plus 12-h) cosine fits of transcriptomic clock trajectories.}
Subject-centered Peters 2015, PASTA, and REG predictions in the control arms of the five RNA cohorts in Figure~2B (Braun, $n = 11$; Arnardottir, $n = 14$; M\"{o}ller-Levet, $n = 26$; Archer 2024, $n = 20$; Archer 2014, $n = 22$).
Points and error bars, hourly means \captionpm{} s.e.m.; dashed curves, 24-h cosine fits; solid curves, 24-h plus 12-h harmonic fits; red circles, maxima of the two-harmonic curves (clock hour annotated for Peters 2015); blue and tan shading, nighttime (21:00--06:00) and afternoon (12:00--18:00) windows.}
\end{center}

\clearpage
\begin{center}
\includegraphics[width=\linewidth,height=0.76\textheight,keepaspectratio]{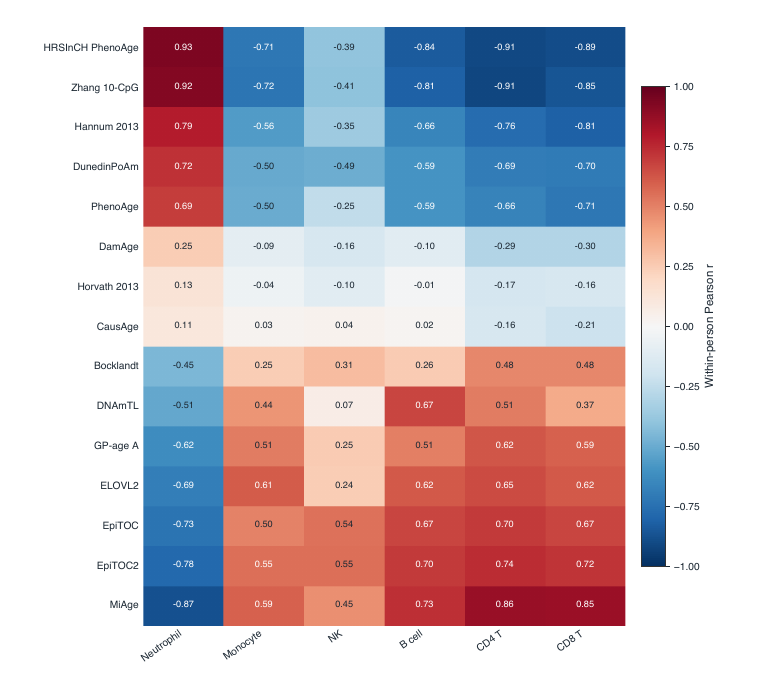}
\captionof{figure}{\textbf{Within-person correlations between rhythmic epigenetic clocks and estimated leukocyte fractions.}
Within-person Pearson correlation coefficients ($r$) between participant-centered clock estimates and Salas-estimated leukocyte proportions across the 15 epigenetic clocks with FDR $< 0.05$ in the \"{A}mm\"{a}l\"{a} series ($n = 15$ men, 199 profiles; full 31-clock neutrophil correlations in Supplementary Table~3).}
\end{center}

\clearpage
\begin{center}
\includegraphics[width=\linewidth,height=0.76\textheight,keepaspectratio]{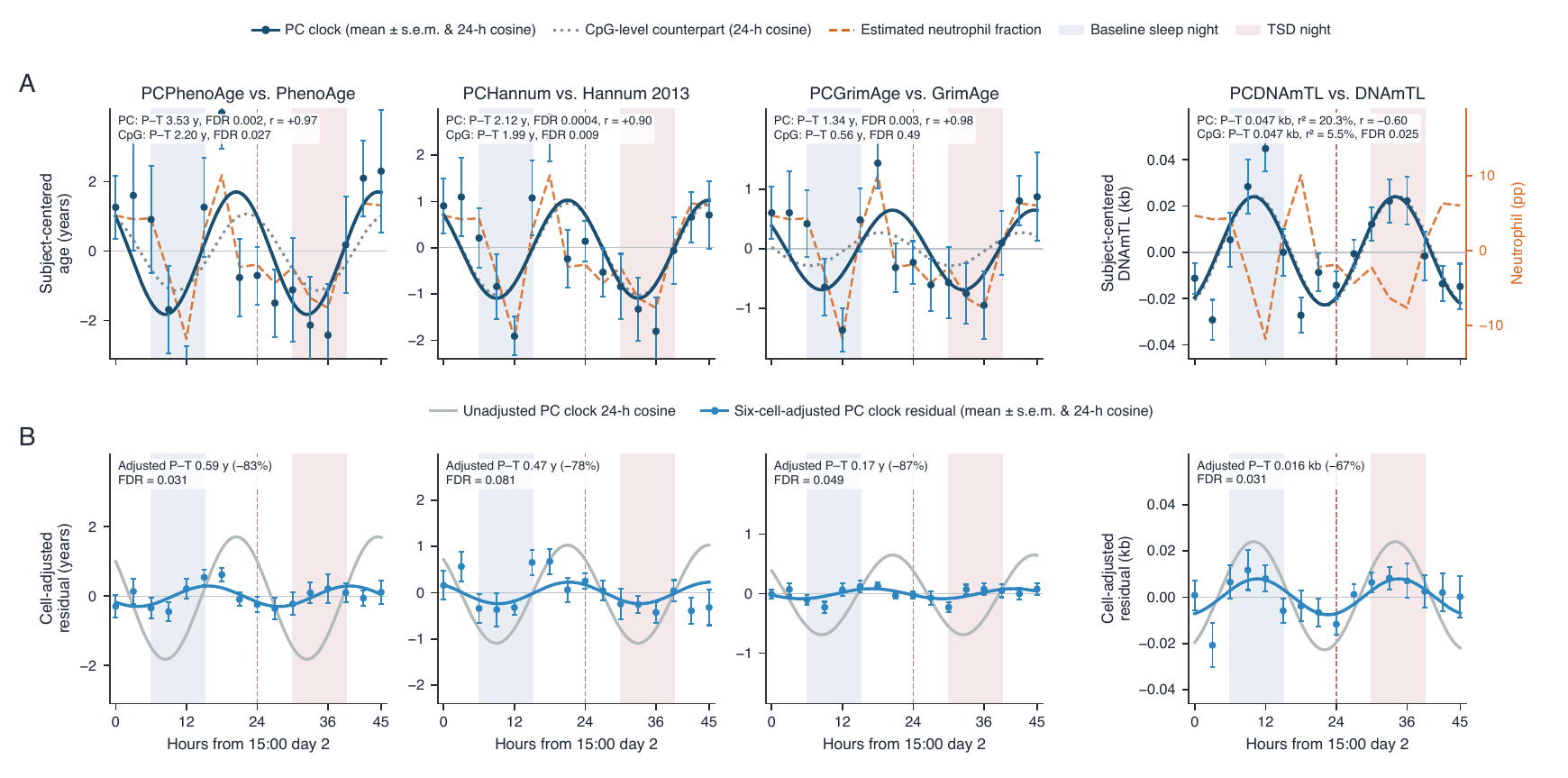}
\captionof{figure}{\textbf{Principal-component epigenetic clocks sharpen circadian leukocyte tracking.}
\textbf{(A)} Subject-centered 45-hour trajectories of four 78,464-CpG principal-component (PC) clocks (PCPhenoAge, PCHannum, PCGrimAge, and PCDNAmTL; dark blue points \captionpm{} s.e.m.\@ and solid 24-h cosine fits) in the \"{A}mm\"{a}l\"{a} cohort ($n = 15$ men, 199 profiles), plotted alongside their CpG-level counterparts (gray dotted 24-h cosine fits) and Salas-estimated neutrophil fraction (orange dashed lines, right $y$-axis in percentage points, pp).
\textbf{(B)} Six-cell-adjusted PC-clock residuals (blue points \captionpm{} s.e.m.\@ and solid 24-h cosine fits) compared with the unadjusted PC-clock cosine curves (pale gray) on matching $y$-scales.
Light blue and light pink shading mark the baseline sleep night and total sleep deprivation (TSD) night, respectively; vertical red dashed lines mark 24 hours; insets report fitted peak-to-trough (P--T) swings, Benjamini--Hochberg FDR values, within-person neutrophil correlations ($r$), $r^2$ for DNAmTL, and percentage swing reductions after six-cell adjustment.}
\end{center}

\clearpage
\begin{center}
\includegraphics[width=\linewidth,height=0.76\textheight,keepaspectratio]{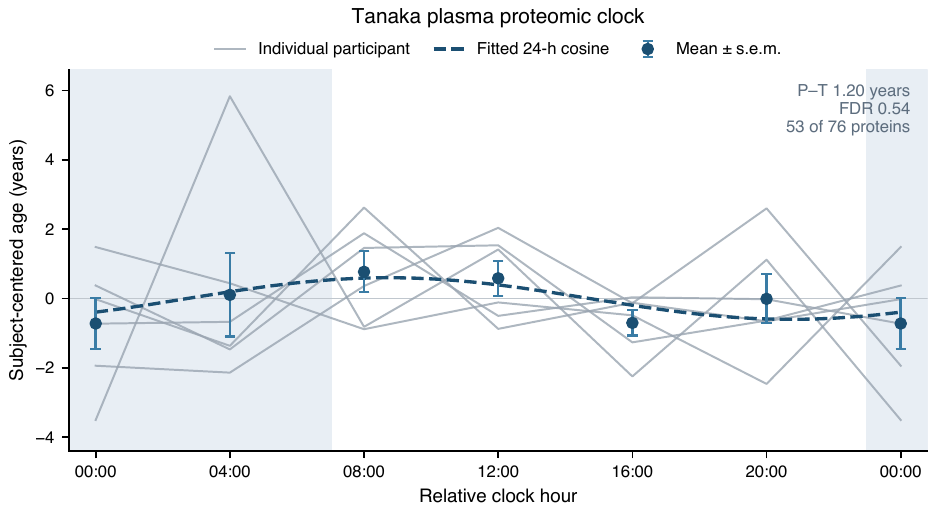}
\captionof{figure}{\textbf{Twenty-four-hour profile of the Tanaka plasma proteomic clock.}
Participant-centered Tanaka clock estimates (53 of 76 model proteins measured) across 78 cell-free SomaScan plasma samples collected every 4 hours over two study days from six men (Depner et al., Figshare 5752650).
Gray lines, individual participant means per clock hour; points and error bars, group means \captionpm{} s.e.m.; dashed curve, fitted 24-h cosine (P--T swing $= 1.20$ years, FDR $= 0.54$); blue shading, nighttime interval.}
\end{center}

\clearpage
\section*{Supplementary Tables}
\captionof{table}{\textbf{Human blood time-series datasets analyzed in this study.} Sample counts are those retained after quality control (Methods). Accessions are Gene Expression Omnibus, ArrayExpress, Open Science Framework, or Figshare identifiers.}\label{tab:supp1}
\cohorttable{(a) DNA methylation}
{\fontsize{9}{11}\selectfont\setlength{\tabcolsep}{3pt}\renewcommand{\arraystretch}{1.12}
\noindent\begin{tabularx}{\linewidth}{@{}>{\raggedright\arraybackslash}p{.17\linewidth}>{\raggedright\arraybackslash}p{.115\linewidth}>{\raggedright\arraybackslash}p{.19\linewidth}>{\raggedright\arraybackslash}p{.23\linewidth}Y@{}}
\toprule
Cohort / accession & People /\newline samples & Tissue / platform & Sampling & Conditions \\
\midrule
\"{A}mm\"{a}l\"{a} et al. 2025\newline OSF qx7w3$^{a}$ & 15 / 199$^{b}$ & Leukocytes; MethylationEPIC v1 & Every 3 hours over 45 hours, starting 15:00 & Baseline sleep--wake, then total sleep deprivation \\[3pt]
Nilsson et al. 2016\newline E-MTAB-\allowbreak 4664 & 13 / 26$^{c}$ & Whole blood; 450K & Single draw at 06:30 & Normal sleep versus one night of total sleep deprivation \\[3pt]
Oh et al. 2019\newline GSE83944 & 1 / 46$^{d}$ & Purified neutrophils; 450K & Every 3 hours over 72 hours; technical duplicates & Unrestricted sleep; 52-year-old man \\[3pt]
Koncevi\v{c}ius et al. 2024\newline GSE247193 & 1 / 23$^{d}$ & Purified neutrophils; MethylationEPIC & Every 3 hours over 24 hours; technical triplicates & Unrestricted sleep; 30-year-old man \\[3pt]
Koncevi\v{c}ius et al. 2024\newline GSE247195 & 1 / 23$^{d}$ & Purified neutrophils; MethylationEPIC & Every 3 hours over 24 hours; technical triplicates & Unrestricted sleep; 54-year-old man \\[3pt]
Koncevi\v{c}ius et al. 2024\newline GSE247197 & 1 / 46$^{d}$ & Neutrophil-depleted remainder; 450K & Every 3 hours over 72 hours; technical duplicates & Same 52-year-old donor as GSE83944 \\[3pt]
\bottomrule\end{tabularx}\par}

\tablenote{$^{a}$ Open Science Framework, \url{https://osf.io/qx7w3/} (DOI 10.17605/OSF.IO/QX7W3); raw IDAT files correspond to MethylationEPIC v1 probe addresses (Methods).}
\tablenote{$^{b}$ 199 scheduled 3-h profiles across 15 men (mean age 23.7 years).}
\tablenote{$^{c}$ 36 arrays processed; 1 sleep-night array failed QC and 2 participants lacked a sleep-night array ($n = 13$ complete pairs).}
\tablenote{$^{d}$ Same-hour technical replicates averaged prior to harmonic regression; sample ZT82 (circadian time 52) in GSE83944 and GSE247197 excluded per GEO outlier annotation.}
\clearpage
\noindent\textbf{Supplementary Table 1 (continued)}
\cohorttable{(b) Blood RNA}
{\fontsize{9}{11}\selectfont\setlength{\tabcolsep}{3pt}\renewcommand{\arraystretch}{1.12}
\noindent\begin{tabularx}{\linewidth}{@{}>{\raggedright\arraybackslash}p{.17\linewidth}>{\raggedright\arraybackslash}p{.115\linewidth}>{\raggedright\arraybackslash}p{.19\linewidth}>{\raggedright\arraybackslash}p{.23\linewidth}Y@{}}
\toprule
Cohort / accession & People /\newline samples & Tissue / platform & Sampling & Conditions \\
\midrule
Braun et al. 2018\newline GSE113883 & 11 / 153$^{e}$ & Whole blood; RNA sequencing (RSEM TPM) & Every 2 hours for 28 hours & Constant routine; first 24 hours used for rhythm analyses \\[3pt]
Arnardottir et al. 2014\newline GSE56931 & 14 / 249 & Whole blood; HuRSTA-2a520709 & Every 4 hours through 38 hours of wakefulness & Baseline sleep--wake, total sleep deprivation, recovery \\[3pt]
M\"{o}ller-Levet et al. 2013\newline GSE39445 & 26 / 427$^{f}$ & Leukocytes; Custom Agilent 44k (GPL15331) & About every 3 hours during a 39--41 hour constant routine & After one week of 8.5-hour versus 5.7-hour nights \\[3pt]
Archer et al. 2014\newline GSE48113 & 22 / 287$^{g}$ & Leukocytes; Custom Agilent 44k (GPL15331) & About every 4 hours across 24 hours in each arm & Sleep in phase versus out of phase with melatonin \\[3pt]
Archer et al. 2024\newline GSE253864 & 20 / 637 & Whole blood; Custom Agilent 8$\times$60k (GPL34112) & Every 4 hours on six protocol days (03:00, 07:00, 11:00, 15:00, 19:00, 23:00) & Clinic baseline, 60 days of $-6^\circ$ head-down tilt, recovery \\[3pt]
Kervezee et al. 2018\newline GSE107537 & 8 / 103 & Peripheral blood mononuclear cells; HT Clariom S (GPL24324) & Every 4 hours across two 24-hour windows & Day schedule versus 10-hour delayed night schedule; time expressed as hours after habitual waking \\[3pt]
\bottomrule\end{tabularx}\par}

\tablenote{$^{e}$ 153 of 165 libraries passed QC; first 24 h ($n = 129$ samples) included in Figure~2B.}
\tablenote{$^{f}$ 427 arrays with complete subject and condition metadata; paired mean comparison restricted to $n = 22$ participants completing both arms.}
\tablenote{$^{g}$ 1 of 287 arrays lacked a sampling timestamp and was omitted from cosine regression; paired mean comparison restricted to $n = 21$ participants completing both arms.}

\bigskip\cohorttable{(c) Cell-free plasma proteomics}
{\fontsize{9}{11}\selectfont\setlength{\tabcolsep}{3pt}\renewcommand{\arraystretch}{1.12}
\noindent\begin{tabularx}{\linewidth}{@{}>{\raggedright\arraybackslash}p{.17\linewidth}>{\raggedright\arraybackslash}p{.115\linewidth}>{\raggedright\arraybackslash}p{.19\linewidth}>{\raggedright\arraybackslash}p{.23\linewidth}Y@{}}
\toprule
Cohort / accession & People /\newline samples & Tissue / platform & Sampling & Conditions \\
\midrule
Depner et al. 2018\newline Figshare 5752650$^{h}$ & 6 / 78 & Cell-free plasma; SomaScan (1,129 aptamers) & Every 4 hours over 24 hours on both study days & Circadian alignment and simulated night-shift misalignment \\[3pt]
\bottomrule\end{tabularx}\par}
\tablenote{$^{h}$ 53 of 76 Tanaka model proteins present on the 1,129-aptamer array; first draw (1 h post-wake) indexed as 08:00 following Depner et al.}

\clearpage
\captionof{table}{\textbf{Pre-imputation feature coverage of epigenetic and transcriptomic clocks across datasets.} Entries report the number (percentage) of published clock CpGs or genes present in each expression or methylation matrix prior to imputation (Methods). Missing CpGs were imputed against the Biolearn SeSAMe 450K reference; Peters 2015 was evaluated on observed genes without imputation; unmeasured PASTA and REG genes (shared 8,113-gene set) were assigned the dataset median across observed clock genes. GSE83944, GSE247193, and GSE247195 profile purified neutrophils; GSE247197 profiles the neutrophil-depleted mononuclear fraction matched to GSE83944. Bottom row: probe coverage for the Salas six-cell reference panel (not evaluated on purified-cell datasets, ---).}\label{tab:supp2}
\cohorttable{(a) DNA methylation clocks -- panel 1 of 2}
{\fontsize{7.5}{8.8}\selectfont\setlength{\tabcolsep}{3pt}\renewcommand{\arraystretch}{0.95}
\noindent\begin{tabular*}{\linewidth}{@{\extracolsep{\fill}}p{.30\linewidth}rrrrr@{}}
\toprule
Clock & Required & \"{A}mm\"{a}l\"{a} & Nilsson & GSE83944 & GSE247193 \\
\midrule
\multicolumn{6}{l}{\textit{Age-predicting clocks (years; $n = 21$)}} \\
Horvath 2013 (pan-tissue) & 353 & 334 (94.6\%) & 353 (100.0\%) & 353 (100.0\%) & 334 (94.6\%) \\
Horvath 2018 (skin \& blood) & 391 & 391 (100.0\%) & 391 (100.0\%) & 391 (100.0\%) & 391 (100.0\%) \\
Hannum 2013 & 71 & 65 (91.5\%) & 71 (100.0\%) & 71 (100.0\%) & 65 (91.5\%) \\
Levine PhenoAge 2018 & 513 & 513 (100.0\%) & 513 (100.0\%) & 513 (100.0\%) & 513 (100.0\%) \\
HRSInCH PhenoAge 2022 & 959 & 959 (100.0\%) & 959 (100.0\%) & 959 (100.0\%) & 959 (100.0\%) \\
Lu GrimAge 2019 & 1,030 & 1029 (99.9\%) & 1030 (100.0\%) & 1030 (100.0\%) & 1029 (99.9\%) \\
Lu GrimAge2 2022 & 1,030 & 1029 (99.9\%) & 1030 (100.0\%) & 1030 (100.0\%) & 1029 (99.9\%) \\
Ying CausAge 2024 & 585 & 420 (71.8\%) & 585 (100.0\%) & 585 (100.0\%) & 420 (71.8\%) \\
Ying DamAge 2024 & 1,089 & 1089 (100.0\%) & 1089 (100.0\%) & 1089 (100.0\%) & 1089 (100.0\%) \\
Ying AdaptAge 2024 & 999 & 999 (100.0\%) & 999 (100.0\%) & 999 (100.0\%) & 999 (100.0\%) \\
Lin 2016 & 99 & 97 (98.0\%) & 99 (100.0\%) & 99 (100.0\%) & 97 (98.0\%) \\
Weidner 2014 & 3 & 3 (100.0\%) & 3 (100.0\%) & 3 (100.0\%) & 3 (100.0\%) \\
Vidal-Bralo 2018 & 8 & 8 (100.0\%) & 8 (100.0\%) & 8 (100.0\%) & 8 (100.0\%) \\
Stochastic P 2024 & 513 & 513 (100.0\%) & 513 (100.0\%) & 513 (100.0\%) & 513 (100.0\%) \\
Stochastic H 2024 & 353 & 334 (94.6\%) & 353 (100.0\%) & 353 (100.0\%) & 334 (94.6\%) \\
GP-age 10 CpG 2023 & 10 & 8 (80.0\%) & 10 (100.0\%) & 10 (100.0\%) & 8 (80.0\%) \\
GP-age 30 CpG 2023 & 30 & 26 (86.7\%) & 30 (100.0\%) & 30 (100.0\%) & 26 (86.7\%) \\
GP-age 71 CpG 2023 & 71 & 61 (85.9\%) & 71 (100.0\%) & 71 (100.0\%) & 61 (85.9\%) \\
GP-age A 2023 & 18 & 16 (88.9\%) & 18 (100.0\%) & 18 (100.0\%) & 16 (88.9\%) \\
GP-age B 2023 & 32 & 27 (84.4\%) & 32 (100.0\%) & 32 (100.0\%) & 27 (84.4\%) \\
GP-age C 2023 & 21 & 18 (85.7\%) & 21 (100.0\%) & 21 (100.0\%) & 18 (85.7\%) \\
\addlinespace[3pt]
\multicolumn{6}{l}{\textit{Pace-of-aging and composite score models ($n = 4$)}} \\
DunedinPACE 2022 & 173 & 173 (100.0\%) & 173 (100.0\%) & 173 (100.0\%) & 173 (100.0\%) \\
DunedinPoAm38 2020 & 46 & 46 (100.0\%) & 46 (100.0\%) & 46 (100.0\%) & 46 (100.0\%) \\
Zhang 10-CpG 2017 & 10 & 8 (80.0\%) & 10 (100.0\%) & 10 (100.0\%) & 8 (80.0\%) \\
Stochastic Z 2024 & 514 & 514 (100.0\%) & 514 (100.0\%) & 514 (100.0\%) & 514 (100.0\%) \\
\addlinespace[3pt]
\multicolumn{6}{l}{\textit{Mitotic and telomere clocks ($n = 4$)}} \\
DNAmTL 2019 [23] & 140 & 140 (100.0\%) & 140 (100.0\%) & 140 (100.0\%) & 140 (100.0\%) \\
EpiTOC 2016 [22] & 385 & 354 (91.9\%) & 385 (100.0\%) & 385 (100.0\%) & 354 (91.9\%) \\
EpiTOC2 2020 & 163 & 151 (92.6\%) & 163 (100.0\%) & 163 (100.0\%) & 151 (92.6\%) \\
MiAge 2018 & 268 & 240 (89.6\%) & 268 (100.0\%) & 268 (100.0\%) & 240 (89.6\%) \\
\addlinespace[3pt]
\multicolumn{6}{l}{\textit{Single-CpG methylation markers ($n = 2$)}} \\
Garagnani ELOVL2 2012 [24] & 1 & 1 (100.0\%) & 1 (100.0\%) & 1 (100.0\%) & 1 (100.0\%) \\
Bocklandt 2011 [25] & 1 & 1 (100.0\%) & 1 (100.0\%) & 1 (100.0\%) & 1 (100.0\%) \\
\midrule
Salas six-cell deconvolution & 600 & 599 (99.8\%) & 257 (42.8\%) & --- & --- \\
\bottomrule\end{tabular*}\par}
\par\smallskip{\footnotesize References [22--25] refer to the reference list in the main manuscript.\par}
\clearpage
\noindent\textbf{Supplementary Table 2 (continued)}
\cohorttable{(a) DNA methylation clocks -- panel 2 of 2}
{\fontsize{8}{10}\selectfont\setlength{\tabcolsep}{3pt}\renewcommand{\arraystretch}{1.06}
\noindent\begin{tabular*}{\linewidth}{@{\extracolsep{\fill}}p{.38\linewidth}rrr@{}}
\toprule
Clock & Required & GSE247195 & GSE247197 \\
\midrule
\multicolumn{4}{l}{\textit{Age-predicting clocks (years; $n = 21$)}} \\
Horvath 2013 (pan-tissue) & 353 & 334 (94.6\%) & 353 (100.0\%) \\
Horvath 2018 (skin \& blood) & 391 & 391 (100.0\%) & 391 (100.0\%) \\
Hannum 2013 & 71 & 65 (91.5\%) & 71 (100.0\%) \\
Levine PhenoAge 2018 & 513 & 513 (100.0\%) & 513 (100.0\%) \\
HRSInCH PhenoAge 2022 & 959 & 959 (100.0\%) & 959 (100.0\%) \\
Lu GrimAge 2019 & 1,030 & 1029 (99.9\%) & 1030 (100.0\%) \\
Lu GrimAge2 2022 & 1,030 & 1029 (99.9\%) & 1030 (100.0\%) \\
Ying CausAge 2024 & 585 & 420 (71.8\%) & 585 (100.0\%) \\
Ying DamAge 2024 & 1,089 & 1089 (100.0\%) & 1089 (100.0\%) \\
Ying AdaptAge 2024 & 999 & 999 (100.0\%) & 999 (100.0\%) \\
Lin 2016 & 99 & 97 (98.0\%) & 99 (100.0\%) \\
Weidner 2014 & 3 & 3 (100.0\%) & 3 (100.0\%) \\
Vidal-Bralo 2018 & 8 & 8 (100.0\%) & 8 (100.0\%) \\
Stochastic P 2024 & 513 & 513 (100.0\%) & 513 (100.0\%) \\
Stochastic H 2024 & 353 & 334 (94.6\%) & 353 (100.0\%) \\
GP-age 10 CpG 2023 & 10 & 8 (80.0\%) & 10 (100.0\%) \\
GP-age 30 CpG 2023 & 30 & 26 (86.7\%) & 30 (100.0\%) \\
GP-age 71 CpG 2023 & 71 & 61 (85.9\%) & 71 (100.0\%) \\
GP-age A 2023 & 18 & 16 (88.9\%) & 18 (100.0\%) \\
GP-age B 2023 & 32 & 27 (84.4\%) & 32 (100.0\%) \\
GP-age C 2023 & 21 & 18 (85.7\%) & 21 (100.0\%) \\
\addlinespace[3pt]
\multicolumn{4}{l}{\textit{Pace-of-aging and composite score models ($n = 4$)}} \\
DunedinPACE 2022 & 173 & 173 (100.0\%) & 173 (100.0\%) \\
DunedinPoAm38 2020 & 46 & 46 (100.0\%) & 46 (100.0\%) \\
Zhang 10-CpG 2017 & 10 & 8 (80.0\%) & 10 (100.0\%) \\
Stochastic Z 2024 & 514 & 514 (100.0\%) & 514 (100.0\%) \\
\addlinespace[3pt]
\multicolumn{4}{l}{\textit{Mitotic and telomere clocks ($n = 4$)}} \\
DNAmTL 2019 [23] & 140 & 140 (100.0\%) & 140 (100.0\%) \\
EpiTOC 2016 [22] & 385 & 354 (91.9\%) & 385 (100.0\%) \\
EpiTOC2 2020 & 163 & 151 (92.6\%) & 163 (100.0\%) \\
MiAge 2018 & 268 & 240 (89.6\%) & 268 (100.0\%) \\
\addlinespace[3pt]
\multicolumn{4}{l}{\textit{Single-CpG methylation markers ($n = 2$)}} \\
Garagnani ELOVL2 2012 [24] & 1 & 1 (100.0\%) & 1 (100.0\%) \\
Bocklandt 2011 [25] & 1 & 1 (100.0\%) & 1 (100.0\%) \\
\midrule
Salas six-cell deconvolution & 600 & --- & --- \\
\bottomrule\end{tabular*}\par}
\clearpage
\noindent\textbf{Supplementary Table 2 (continued)}
\cohorttable{(b) Transcriptomic clocks -- panel 1 of 2}
{\fontsize{8}{10}\selectfont\setlength{\tabcolsep}{3pt}\renewcommand{\arraystretch}{1.06}
\noindent\begin{tabular*}{\linewidth}{@{\extracolsep{\fill}}p{.30\linewidth}rrrrr@{}}
\toprule
Clock & Required & Braun & Arnardottir & M\"{o}ller-Levet & Archer 2014 \\
\midrule
Peters 2015 & 11,908 & 11391 (95.7\%) & 11002 (92.4\%) & 11055 (92.8\%) & 11050 (92.8\%) \\
PASTA & 8,113 & 8113 (100.0\%) & 7404 (91.3\%) & 7201 (88.8\%) & 7198 (88.7\%) \\
REG & 8,113 & 8113 (100.0\%) & 7404 (91.3\%) & 7201 (88.8\%) & 7198 (88.7\%) \\
\bottomrule\end{tabular*}\par}

\bigskip\cohorttable{(b) Transcriptomic clocks -- panel 2 of 2}
{\fontsize{8}{10}\selectfont\setlength{\tabcolsep}{3pt}\renewcommand{\arraystretch}{1.06}
\noindent\begin{tabular*}{\linewidth}{@{\extracolsep{\fill}}p{.38\linewidth}rrr@{}}
\toprule
Clock & Required & Archer 2024 & Kervezee \\
\midrule
Peters 2015 & 11,908 & 9809 (82.4\%) & 11321 (95.1\%) \\
PASTA & 8,113 & 6250 (77.0\%) & 7492 (92.3\%) \\
REG & 8,113 & 6250 (77.0\%) & 7492 (92.3\%) \\
\bottomrule\end{tabular*}\par}

\clearpage
\captionof{table}{\textbf{Twenty-four-hour rhythm statistics and within-person neutrophil correlations for all 31 DNA methylation clocks in the \"{A}mm\"{a}l\"{a} cohort ($n = 15$ men, 199 profiles).} Clocks are grouped into the four classes defined in Methods and ordered by false discovery rate (FDR) within each class. Peak-to-trough (P--T) swing and acrophase (time of fitted maximum, 24-hour clock) come from the participant-centered 24-hour cosine model; boldface indicates FDR $< 0.05$. Neutrophil $r$ is the within-person Pearson correlation between participant-centered clock values and Salas-estimated neutrophil fraction. Higher DNAmTL values represent longer estimated telomeres (younger biological age).}\label{tab:supp3}
{\fontsize{8}{10}\selectfont\setlength{\tabcolsep}{4pt}\renewcommand{\arraystretch}{1.04}
\noindent\begin{tabular*}{\linewidth}{@{\extracolsep{\fill}}l l r r r r@{}}
\toprule
Clock & Unit & P--T swing & Acrophase & FDR & Neutrophil $r$ \\
\midrule
\multicolumn{6}{l}{\textit{Age-predicting clocks (years; $n = 21$; 7 with FDR $< 0.05$)}} \\
\textbf{Hannum 2013} & years & 1.99 & 12:10 & \textbf{0.009} & $+0.79$ \\
\textbf{HRSInCH PhenoAge 2022} & years & 3.03 & 11:54 & \textbf{0.009} & $+0.93$ \\
\textbf{Levine PhenoAge 2018} & years & 2.20 & 13:14 & \textbf{0.027} & $+0.69$ \\
\textbf{GP-age A 2023} & years & 1.25 & 01:02 & \textbf{0.027} & $-0.62$ \\
\textbf{Ying CausAge 2024} & years & 2.23 & 13:49 & \textbf{0.035} & $+0.11$ \\
\textbf{Ying DamAge 2024} & years & 8.29 & 13:03 & \textbf{0.035} & $+0.25$ \\
\textbf{Horvath 2013 (pan-tissue)} & years & 1.18 & 10:27 & \textbf{0.048} & $+0.13$ \\
Stochastic P 2024 & years & 1.88 & 14:02 & 0.065 & $-0.07$ \\
Vidal-Bralo 2018 & years & 0.95 & 11:32 & 0.075 & $+0.65$ \\
Lu GrimAge2 2022 & years & 0.86 & 11:04 & 0.122 & $+0.70$ \\
Ying AdaptAge 2024 & years & 6.63 & 00:57 & 0.122 & $+0.03$ \\
Lu GrimAge 2019 & years & 0.56 & 09:28 & 0.490 & $+0.51$ \\
GP-age 30 CpG 2023 & years & 0.37 & 10:45 & 0.557 & $-0.12$ \\
Horvath 2018 (skin \& blood) & years & 0.30 & 14:49 & 0.560 & $-0.06$ \\
Weidner 2014 & years & 1.32 & 22:19 & 0.581 & $-0.63$ \\
GP-age B 2023 & years & 0.38 & 14:58 & 0.786 & $+0.18$ \\
Lin 2016 & years & 0.33 & 15:59 & 0.893 & $+0.24$ \\
GP-age 71 CpG 2023 & years & 0.14 & 09:01 & 0.898 & $-0.06$ \\
GP-age 10 CpG 2023 & years & 0.19 & 07:12 & 0.898 & $-0.17$ \\
Stochastic H 2024 & years & 0.35 & 16:22 & 0.924 & $-0.49$ \\
GP-age C 2023 & years & 0.07 & 18:29 & 0.976 & $-0.09$ \\
\addlinespace[3pt]
\multicolumn{6}{l}{\textit{Pace-of-aging and composite score models ($n = 4$; 2 with FDR $< 0.05$)}} \\
\textbf{Zhang 10-CpG 2017} & score & 0.338 & 11:39 & \textbf{0.0007} & $+0.92$ \\
\textbf{DunedinPoAm38 2020} & years/year & 0.030 & 11:37 & \textbf{0.048} & $+0.72$ \\
Stochastic Z 2024 & score & 1.20 & 12:54 & 0.178 & $-0.24$ \\
DunedinPACE 2022 & years/year & 0.009 & 15:22 & 0.614 & $+0.29$ \\
\addlinespace[3pt]
\multicolumn{6}{l}{\textit{Mitotic and telomere clocks ($n = 4$; 4 with FDR $< 0.05$)}} \\
\textbf{DNAmTL 2019} & kb & 0.047 & 01:17 & \textbf{0.025} & $-0.51$ \\
\textbf{MiAge 2018} & divisions & 54.83 & 23:31 & \textbf{0.025} & $-0.87$ \\
\textbf{EpiTOC 2016} & mitotic score & 0.0047 & 23:25 & \textbf{0.043} & $-0.73$ \\
\textbf{EpiTOC2 2020} & mitotic score & 226.55 & 23:25 & \textbf{0.048} & $-0.78$ \\
\addlinespace[3pt]
\multicolumn{6}{l}{\textit{Single-CpG methylation markers ($n = 2$; 2 with FDR $< 0.05$)}} \\
\textbf{Garagnani ELOVL2 2012} & beta value & 0.013 & 00:43 & \textbf{0.032} & $-0.69$ \\
\textbf{Bocklandt 2011} & beta value & 0.016 & 00:20 & \textbf{0.048} & $-0.45$ \\
\bottomrule\end{tabular*}\par}